# Reconfigurable silicon Talbot processor for user-defined rational repetition-rate control using a parallel microring bank

JOSÉ CAPMANY,[1,*] DANIEL PÉREZ,[2] AND JOSÉ AZAÑA[3]

[1]*ITEAM Research Institute, Universitat Politècnica de València, Camino de Vera s/n, 46022 Valencia, Spain*
[2]*iPronics Programmable Photonics S.L., Valencia, Spain*
[3]*Institut National de la Recherche Scientifique, Centre Énergie Matériaux Télécommunications, Montréal, Québec, Canada*
*jcapmany@iteam.upv.es

**Abstract:** We propose a silicon photonic circuit that performs the complete phase-controlled temporal Talbot method. It changes the repetition rate of an optical pulse train by rational factors, without dispersive media and in a user-defined, reconfigurable manner. An on-chip phase modulator applies the temporal Talbot phase, and a parallel microring bank applies the spectral phase line by line. We target a design in which the period of an input pulse train is multiplied by a programmable factor $q_1/q_2$. We prove that the combined spectral phase to be applied by the microring bank is periodic in the comb-line index. As a result, rings spanning $m$ comb spacings, where $m$ sets the achievable values of $q_2$, and $m \cdot q_1$ arms process arbitrarily broad combs. For a 10 GHz comb, an 18-arm design provides seven reprogrammable period-multiplication factors between 1/6 and 3. Simulations predict mean intensity errors of at most 4.2% and a signal-to-noise ratio up to 3.5 dB higher than that of dispersive implementations. The latter results from the discrete line-by-line filtering inherently performed by the microring bank. We also model mode-locked lasers and soliton microcombs as inputs and derive the requirements they must meet.

## 1. Introduction

The temporal Talbot effect produces self-images of a periodic optical pulse train when its frequency comb acquires a quadratic spectral phase that satisfies a Talbot condition [1,2]. Fractional Talbot conditions multiply the repetition rate by an integer $q$ while preserving the power spectrum. The effect underlies noiseless amplification of repetitive signals [3,4], conversion of continuous-wave light into pulses [5], and signal denoising [6]. The generalized theory of Romero Cortés and co-workers combines temporal and spectral Talbot phases in the phase-controlled Talbot methods [7–9]. These methods transform a pulse train of period $t_r$ into one of period $r \cdot t_r$ for any rational $r = q_1/q_2$ while preserving the energy. Values $r > 1$ multiply the period (repetition-rate division), and values $r < 1$ divide it (repetition-rate multiplication). They have been used to control comb line spacing over six orders of magnitude [10] and to multiply repetition rates by fractional factors [11].

Most implementations obtain the quadratic spectral phase from fiber dispersion or chirped fiber Bragg gratings. For a 10 GHz train, doubling the repetition rate requires about 37 km of standard single-mode fiber, and the fractional factors of the phase-controlled temporal Talbot method (PCTTM) require up to hundreds of kilometers [8]. This scaling prevents integration and slows reconfiguration. Dispersion is, however, not essential, because only the discrete phase at each comb line matters. Periodic Talbot filters [12] and line-by-line phase-only pulse shaping in bulk optics [13,14] achieve integer repetition-rate multiplication with a spectral phase that repeats every $q$ lines. Recent integrated demonstrations doubled the rate of a 10 GHz train with discretized, modulo-$2\pi$ phase filters in silicon Bragg gratings [15], and with cascaded Mach–Zehnder and delay-line interferometers in silicon nitride [16]. These devices implement a single multiplication factor and do not perform the temporal-phase step needed for fractional factors.

Programmable photonic circuits, such as hexagonal waveguide meshes [17,18], offer reconfigurability, and line-by-line spectral shaping with silicon microring filter banks is a mature technique [19–21]. Wang et al. [20] demonstrated an eight-channel silicon pulse shaper with replica-generation rings, tunable channels and recombination rings. Cohen et al. [21] recently demonstrated a six-channel silicon microring filter bank with inline phase control that resolves comb lines spaced by 3–5 GHz. What has been missing is a design that maps the complete PCTTM, including rate division by fractional factors, onto such a filter bank with a fixed and practical number of channels, together with the rules needed to operate it.

This paper provides that design and validates it numerically. Specifically, we propose and study a chip design aimed at multiplying the input pulse-train period $t_r$ by a rational factor $r = q_1/q_2$, in which $q_1$ and $q_2$ (coprime integers) can be varied over a wide range of values. The main contributions of the paper are four:

(i) A proof that the combined spectral phase of the PCTTM is periodic in the comb-line index with period exactly $q_1q_2$. The proof yields a necessary and sufficient filter-bank rule: rings with free spectral range (FSR) $m \cdot \nu_r$ and $m \cdot q_1$ arms serve every line of an arbitrarily broad comb if and only if every supported $q_2$ divides $m$.

(ii) A complete 220 nm silicon-on-insulator (SOI) circuit for a 10 GHz input pulse train, consisting of an on-chip phase modulator and an 18-arm ring bank, that provides seven reprogrammable period-multiplication factors between 1/6 and 3.

(iii) The operating rules the circuit requires. The calibration must be referenced to the common group delay, co-directional buses equalize the arm paths, the comb rate must be locked to the ring FSR, and heater crosstalk must be corrected in closed loop.

(iv) A circuit-level validation that includes fabrication, locking, timing, noise and nonlinear limits (detailed in the appendices), together with a comparison with a programmable-mesh implementation and an extension to comb sources other than electro-optic combs, namely mode-locked lasers and soliton microcombs.

Table 1 positions this work with respect to previous implementations.

**Table 1. Comparison with previous implementations of Talbot repetition-rate control**

| Implementation | Platform | Period factors $r$ | Reprog. | $r > 1$ |
| --- | --- | --- | --- | --- |
| Dispersive fiber + phase modulator [8] | fiber | rational ($r = 4/3–7/2$) | no | yes |
| Line-by-line bulk shaper [13] | bulk optics | $1/q$ (integer $q$) | yes | no |
| Discretized Bragg phase filter [15] | Si | 1/2 | no | no |
| Cascaded MZI and delay lines [16] | $Si_3N_4$ | 1, 1/2 | switchable | no |
| Ring filter bank (general shaping) [21] | Si | not Talbot-specific | yes | no |
| This work | Si | 1/6, 1/3, 1/2, 2/3, 3/2, 2, 3 | yes | yes |

## 2. Principle of operation

### *2.1 Phase-controlled temporal Talbot method*

Consider a pulse train of period $t_r$ and its comb of line spacing $\nu_r = 1/t_r$. The discrete temporal Talbot propagator applies to the $k$-th comb line the phase [7,8]

$$\varphi_{k;p,q} = \sigma\pi\frac{p}{q}k^2 \tag{1}$$

which, for coprime natural numbers $p$ and $q$, produces a train of period $t_r/q$. Here $\sigma = \pm 1$ sets the sign convention; for propagation in a dispersive medium, $\sigma = \mathrm{sgn}(\beta_2)$. The dual spectral Talbot propagator applies to the $n$-th pulse the temporal phase

$$\phi_{n;s,q} = -\sigma\pi\frac{s}{q}n^2 \tag{2}$$

which divides the line spacing by $q$ and leaves the pulse period unchanged. After this temporal phase, the divided comb carries the spectral phase $\varphi_{k;p,q}$, where $p$ follows from $s$ and $q$ through the Fourier-dual relations of the Talbot phases [7,8].

The PCTTM transforms the period $t_r$ into $r \cdot t_r$, with $r = q_1/q_2$ and $q_1$, $q_2$ coprime, in three steps [7,8]. First, a temporal phase $\phi_{n;s1,q1}$ (TPM1) divides the line spacing to $\nu_r/q_1$. Second, the spectral phase $-\varphi_{k;p1,q1}$ (SPF1) cancels the phase acquired in the first step, which multiplies the pulse period by $q_1$. Third, the spectral phase $\varphi_{k;p2,q2}$ (SPF2) divides the period by $q_2$. SPF1 and SPF2 act on the same comb, so they merge into a single spectral phase applied to the lines $k \cdot \nu_r/q_1$:

$$\Phi_k = \pi \frac{n\,k^2}{q_1 q_2}, \qquad n = p_2 q_1 - p_1 q_2 \tag{3}$$

The output pulses have period $r \cdot t_r$ and peak power $r$ times the input peak power, because the energy is only redistributed. A final temporal phase that flattens the pulse-to-pulse phase of the output does not affect the intensity and is omitted here, as in the experiments of [8].

### *2.2 Periodicity of the combined phase and filter-bank rule*

Because $\gcd(p_1,q_1) = \gcd(p_2,q_2) = \gcd(q_1,q_2) = 1$, where gcd denotes the greatest common divisor, the integer $n$ in Eq. (3) is coprime with $q_1q_2$. Shifting $k$ by $P$ changes $\Phi_k$ by $\pi n(2kP + P^2)/(q_1q_2)$. This change is a multiple of $2\pi$ for every $k$ if and only if $q_1q_2$ divides $nP$ and $n \cdot P^2/(q_1q_2)$ is even. The first condition is necessary because the change must also hold for $k + 1$, and the difference between the two cases, $2\pi nP/(q_1q_2)$, must itself be a multiple of $2\pi$. Since $n$ is coprime with $q_1q_2$, the first condition is equivalent to $q_1q_2$ dividing $P$. The free parameter $p_2$ can always be chosen so that $n \cdot q_1q_2$ is even. Choosing $s_1$ with $s_1q_1$ even also keeps the divided comb on the original frequency grid, with no half-line offset. The smallest period $P$ is then exactly $q_1q_2$:

$$\Phi_{k+q_1q_2} \equiv \Phi_k \ (\text{mod } 2\pi) \tag{4}$$

Adding an arbitrary linear phase (a pure delay) does not change the $k$-dependent term, so no choice of delay shortens this period. The periodicity is the key to a compact implementation with microrings. An add-drop ring whose FSR equals $M$ line spacings drops the family of lines $k \equiv a$ (mod $M$), and a single arm with one phase shifter can serve the whole family only if all its lines need the same phase, i.e., if $q_1q_2$ divides $M$.

Let $Q_2$ be the set of denominators $q_2$ to be supported (which divide the period, i.e., multiply the repetition rate) and $q_{1,\text{max}}$ the largest numerator $q_1$ to be supported (which multiplies the period, i.e., divides the repetition rate). A parallel ring bank with FSR = $m \cdot \nu_r$ implements the PCTTM spectral phase on combs spanning more than one FSR, for every $r = q_1/q_2$ with $q_1 \leq q_{1,\text{max}}$ and $q_2 \in Q_2$, if and only if every element of $Q_2$ divides $m$. The required number of arms is $m \cdot q_{1,\text{max}}$, and the most compact choice is $m = \text{lcm}(Q_2)$, where lcm denotes the least common multiple. In summary:

$$q_2 \mid m, \qquad \text{FSR} = m\,\nu_r, \qquad N_{\text{arms}} = m\,q_{1,\text{max}} \tag{5}$$

Sufficiency follows from Eq. (4) with $M = m \cdot q_1$. Necessity follows because $q_1q_2 \mid m \cdot q_1$ is equivalent to $q_2 \mid m$, and because the minimal period of $\Phi_k$ is exactly $q_1q_2$. Periodic Talbot filters [12,13] correspond to the special case $q_1 = 1$ and a single factor. The technique extends this to the full PCTTM and to a reconfigurable set of factors.

### *2.3 Circuit architecture*

Figure 1 summarizes the proposed processor. Figure 1(a) shows the signal chain for $r = 3/2$, using simulated traces. Figure 1(b) shows the circuit. The comb first passes a travelling-wave carrier-depletion phase modulator [22], which applies $\phi_{n;s1,q1}$ with a $q_1$-periodic multilevel drive synchronous with the pulse clock. It then enters the input bus of a bank of $N_{\text{arms}}$ demultiplexing racetrack rings $D_a$. Each ring drops one family of lines into its arm, which contains a thermal phase shifter $\varphi_a$ and a tap photodiode used for locking. Multiplexing rings $M_a$ add the families onto an output bus. The topology follows the silicon pulse shaper of [20], with the channel delays replaced by phase shifters.

The output bus propagates in the same direction as the input bus. The optical path through arm $a$, $a \cdot p + L_{\text{arm}} + (N_{\text{arms}} - 1 - a) \cdot p$ for ring pitch $p$, is therefore the same for every arm. The common group delay is then a true delay, and each arm phase equals the target phase plus a static calibration offset. Rings not needed in a given configuration are parked midway between two comb lines.

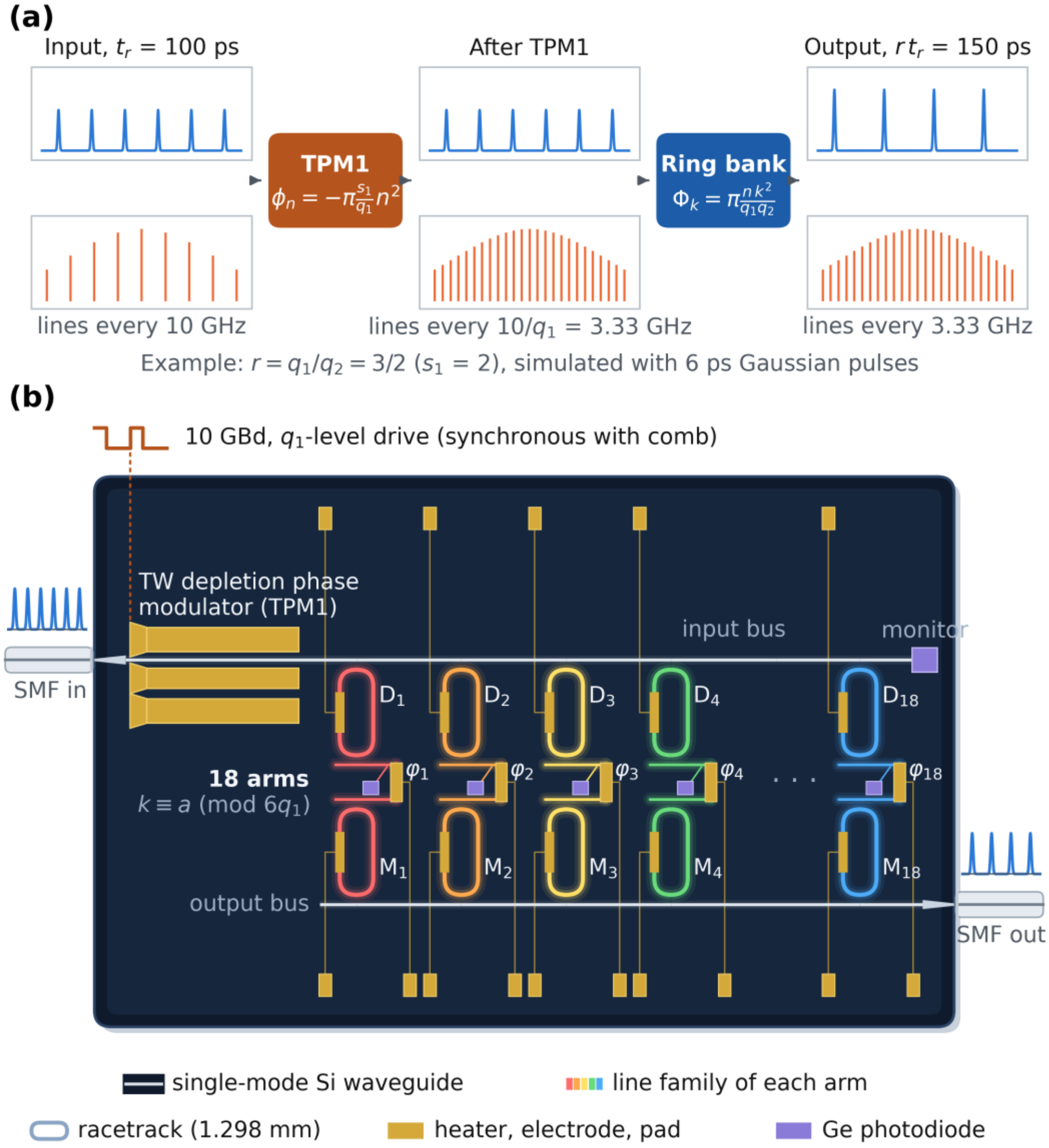

**Fig. 1.** (a) Principle of the processor for $r = 3/2$, with simulated time traces (top) and spectra (bottom). The temporal phase modulation (TPM1) divides the comb line spacing without changing the intensity. The ring bank then applies the combined spectral Talbot phase, producing pulses every 150 ps with 1.5 times the input peak power. (b) Circuit on 220 nm SOI: travelling-wave (TW) phase modulator with ground–signal–ground (GSG) electrodes, demultiplexing racetracks $D_a$, arms with thermal phase shifters $\varphi_a$ and tap photodiodes, multiplexing racetracks $M_a$, and co-directional single-mode input and output bus waveguides, each coupled to one

single-mode fiber (SMF) through an inverse-taper edge coupler. Ring and arm colors identify the comb-line family handled by each channel. Only 5 of the 18 channels are drawn.

## 3. Design for a 10 GHz comb on 220 nm silicon-on-insulator

We target a 10 GHz electro-optic comb [23] with transform-limited 6 ps pulses at 1550 nm, as in the experiments of [8]. Choosing $m = 6$ (FSR = 60 GHz) supports $Q_2 = \{1, 2, 3, 6\}$. Choosing $q_{1,\mathrm{max}} = 3$ requires 18 arms and a finest line spacing of 3.33 GHz. The supported factors are $r \in \{1/6, 1/3, 1/2, 2/3, 3/2, 2, 3\}$, corresponding to output rates of 60, 30, 20, 15, 6.67, 5 and 3.33 GHz. Figure 2(a) illustrates the periodicity of Eq. (4) for $r = 3/2$, and Fig. 2(b) shows the 18 demultiplexing rings aligned with the 3.33 GHz comb.

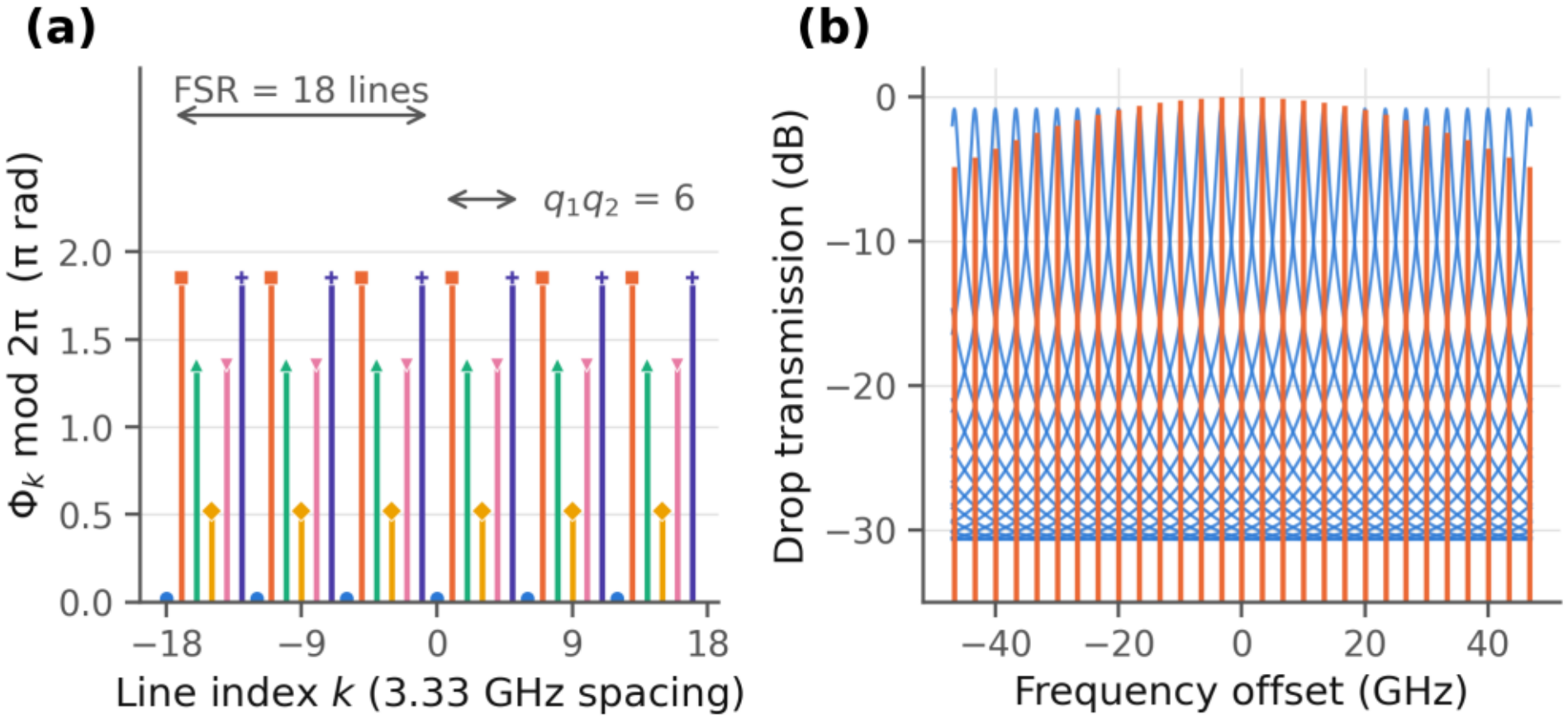

**Fig. 2.** (a) Combined spectral phase $\Phi_k$ (mod $2\pi$) of the PCTTM for $r = 3/2$ on the 3.33 GHz comb produced by the modulator. Marker shapes and colors repeat every $q_1q_2 = 6$ lines, and one ring FSR spans 18 lines. (b) Simulated drop responses of the 18 demultiplexing rings (blue) and comb lines (orange) for the same mode.

Table 2 lists the programming of every mode. The modulator levels were offset to minimize the drive swing, which reaches 2.5 $V_{pp}$ for $q_1 = 2$ and 3.3 $V_{pp}$ for $q_1 = 3$.

**Table 2. Programming of the processor for a 10 GHz input comb**

| $r$ | Output (GHz) | $(s_1, p_1, p_2)$ | TPM levels ($\pi$) | Arms | Arm-phase pattern ($\pi$) | $\beta_2 z$ ($ps^2$) / SMF (km) |
| --- | --- | --- | --- | --- | --- | --- |
| 1/2 | 20 | (–, –, 1) | off | 6 | 0, 0.5 | 796 / 36.7 |
| 1/3 | 30 | (–, –, 2) | off | 6 | 0, 0.667, 0.667 | 531 / 24.4 |
| 1/6 | 60 | (–, –, 1) | off | 6 | 0, 0.167, 0.667, 1.5, 0.667, 0.167 | 265 / 12.2 |
| 2/3 | 15 | (1, 1, 1) | 0.5, 0 | 12 | 0, 1.833, 1.333, 0.5, 1.333, 1.833 | 1061 / 48.9 |
| 3/2 | 6.67 | (2, 2, 1) | 0.667, 0, 0 | 18 | 0, 1.833, 1.333, 0.5, 1.333, 1.833 | 2387 / 110 |
| 2 | 5 | (1, 1, –) | 0.5, 0 | 12 | 0, 1.5 | 3183 / 147 |
| 3 | 3.33 | (2, 2, –) | 0.667, 0, 0 | 18 | 0, 1.333, 1.333 | 4775 / 220 |

Arm $a$ is assigned to lines $k \equiv a \pmod{6q_1}$, and the arm-phase pattern repeats with period $q_1q_2$. The last column gives the minimum dispersion of an equivalent fiber implementation, $2\pi|\beta_2|z = (q_1/q_2)t_r^2$ [7], and the corresponding length of SMF-28.

Table 3 summarizes the device parameters. The racetracks use 2 µm-wide strip waveguides in the straight sections, for low propagation loss and low sensitivity of the group index to width, with Euler bends tapering to single-mode width. With $n_g = 3.85$, the 60 GHz FSR requires a round-trip length of 1.298 mm. The loaded linewidth $\Gamma = 1.2$ GHz results from the trade-off of Section 5.3, and it requires 5.7% power coupling per coupler for an intrinsic loss of 0.4 dB/cm. The group-velocity dispersion $\beta_2 = 1.2$ $ps^2/m$ lies between the material dispersion of silicon at 1550 nm (1.0 $ps^2/m$, from its Sellmeier relation [24]) and that of a 220 nm planar slab waveguide (about 1.6 $ps^2/m$, from a one-dimensional mode calculation), which a 2 µm-wide strip approaches. Its exact value must be obtained with a mode solver for the chosen process; Section 5.7 quantifies its effect. Because $\Gamma$ is comparable with the linewidths measured in [21], we also analyze a conservative scenario with the intrinsic $Q$ measured there ($6.15 \times 10^5$, equivalent to 1.1 dB/cm) and $\Gamma = 1.8$ GHz.

**Table 3. Main device parameters (nominal scenario)**

| Element | Parameter | Value |
| --- | --- | --- |
| Ring waveguide | width / $n_g$ / $n_{\mathrm{eff}}$ / $\beta_2$ / loss | 2.0 µm / 3.85 / 2.78 / 1.2 $ps^2 m^{-1}$ / 0.4 dB $cm^{-1}$ |
| Racetrack | length / FSR / $\kappa^2$ per coupler | 1.298 mm / 60 GHz / 5.7% |
| Ring response | $\Gamma$ / $Q_L$ / $Q_i$ / drop loss | 1.2 GHz / $1.6 \times 10^5$ / $1.7 \times 10^6$ / 0.87 dB |
| Ring tuning | range / efficiency | 1 FSR (≈6.4 K) / 9.3 GHz $K^{-1}$ |
| Arms | length / phase range | 0.5 mm / $2\pi$ (0.38 rad $K^{-1}$) |
| Bank | rings / pitch / core area | 36 / 250 µm / ≈4.5 × 2 $mm^2$ |
| Phase modulator | type / length / $V_\pi$ / loss | TW depletion / 4 mm / 5 V / 3.2 dB |
| Modulator drive | rate / swing | 10 GBd / 2.5–3.3 $V_{pp}$ ($q_1 = 2, 3$) |

## 4. Numerical model

The input is a periodic train of Gaussian pulses sampled at 0.1 ps over a window of 120 periods. The window length is a multiple of every Talbot period involved, so the discrete Fourier transform resolves the comb lines exactly. The modulator applies the staircase phase $\phi_{n;s1,q1}$, with transitions midway between pulses, filtered by a Gaussian electrical response of 30 GHz bandwidth. It also includes 0.8 dB/mm optical loss, a residual amplitude modulation of 0.12 dB per radian, and optional timing skew and jitter. Waveguides follow $\beta(\omega) = \beta_0 + \beta_1 \Delta\omega + \beta_2 \Delta\omega^2/2$ with propagation loss. Each ring is a symmetric add-drop resonator with self-coupling $t = (1 - \kappa^2)^{1/2}$, round-trip amplitude transmission $\rho$ and round-trip phase $\theta(f) = \beta(f)L + \varphi_h$, where $f$ is the optical frequency (in Hz) and $\varphi_h$ is the heater phase. Its through and drop responses are

$$T = \frac{t(1 - \rho\, e^{-i\theta})}{1 - t^2 \rho\, e^{-i\theta}}, \qquad D = \frac{-\kappa^2 \rho^{1/2} e^{-i\theta/2}}{1 - t^2 \rho\, e^{-i\theta}} \tag{6}$$

The transfer function of the processor is the sum over arms of the products of four factors. These are the through responses of the upstream demultiplexing rings, the drop of ring $\mathrm{D}_a$, the arm propagation with phase $\varphi_a$, and the drop of ring $\mathrm{M}_a$. Each term also includes the through responses of the downstream multiplexing rings and the common bus propagation. All crosstalk paths, parked rings and the dispersion-induced walk-off of the ring resonances from the equally spaced comb are thereby included. Because the signal is periodic, the transfer function only needs to be evaluated at the occupied comb-line frequencies, which reduces the computation by more than an order of magnitude with identical results.

Calibration places each ring resonance on its assigned line. It then sets each arm phase to the target value minus the static path phase measured at that arm's central line. This measurement must be referenced to the common group delay $\tau_c$ of the bus and arm paths. Without this reference, the calibration leaves a phase staircase of $2\pi j \cdot \mathrm{FSR} \cdot \tau_c$ across FSR replicas $j$, which in our simulations produced 57–73% intensity error. After calibration, the following impairments are applied as zero-mean Gaussian variables: lock errors (differential resonance detuning), arm-phase errors, ring-to-ring spreads of FSR, coupling and loss, and heater crosstalk. The figure of merit is the energy-normalized RMS intensity error with respect to the ideal PCTTM output, after alignment with sub-sample resolution:

$$\varepsilon = \frac{\|\hat{I}_{\mathrm{chip}} - \hat{I}_{\mathrm{ideal}}\|_2}{\|\hat{I}_{\mathrm{ideal}}\|_2}, \qquad \hat{I} = \frac{I}{\langle I \rangle} \tag{7}$$

where $I(t)$ is the output intensity, $\hat{I} = I/\langle I \rangle$ its energy-normalized version, $\langle \cdot \rangle$ the average over the simulation window and $\|\cdot\|_2$ the Euclidean norm over all time samples. We also report the suppression of spurious RF tones in the detected output and the peak-to-peak variation of the output pulse amplitudes.

## 5. Results

### *5.1 PCTTM operation*

With ideal, lossless line-by-line phases, the model reproduces the PCTTM exactly for every mode of Table 2. The output period is $r \cdot t_r$, the peak power is $r$ times the input peak, and the pulse-to-pulse uniformity is better than $2 \times 10^{-4}$. Figure 3 follows the $r = 3/2$ mode step by step. The modulator leaves the intensity unchanged and divides the line spacing to 3.33 GHz [Figs. 3(c) and 3(d)]. The ring processor then concentrates the energy into pulses every 150 ps with 1.5 times the input peak power, without changing the power spectrum [Figs. 3(e) and 3(f)].

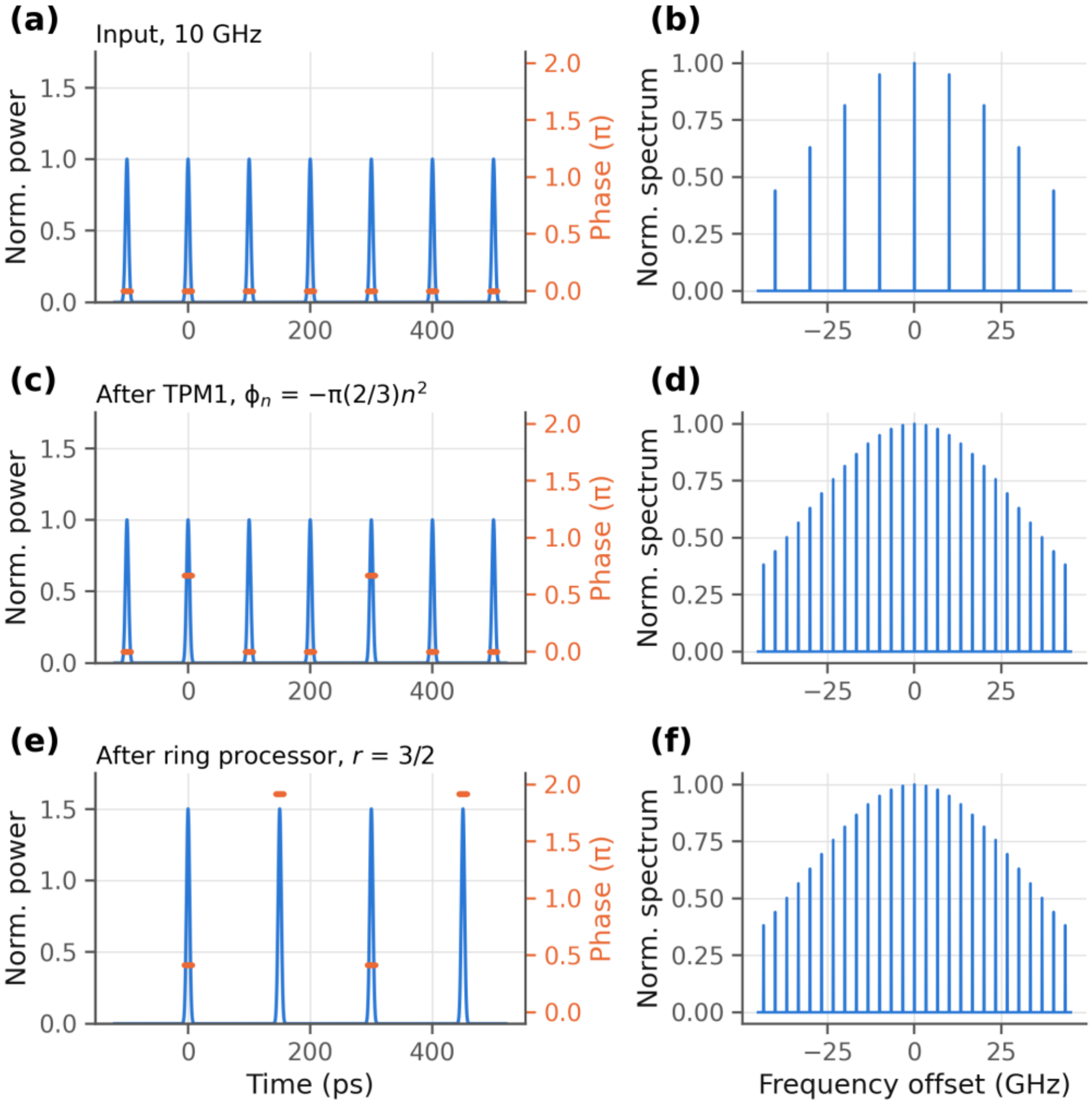

**Fig. 3.** Simulated PCTTM for $r = 3/2$. (a), (c), (e) Intensity (blue) and pulse phase (orange); (b), (d), (f) power spectra. (a), (b) 10 GHz input; (c), (d) after the temporal phase $\phi_n = -\pi(2/3)n^2$; (e), (f) after the ring processor.

Figure 4 shows all seven modes simulated with the complete circuit model. The model includes the realistic modulator, 1.2 GHz rings, 5 MHz rms differential lock error, 0.02 rad rms arm-phase error and $10^{-4}$ rms FSR spread. The chip output, normalized by its insertion loss, is indistinguishable from the ideal PCTTM on the scale of the figure. Table 4 gives statistics over random chip instances for both loss scenarios, together with the RF metrics.

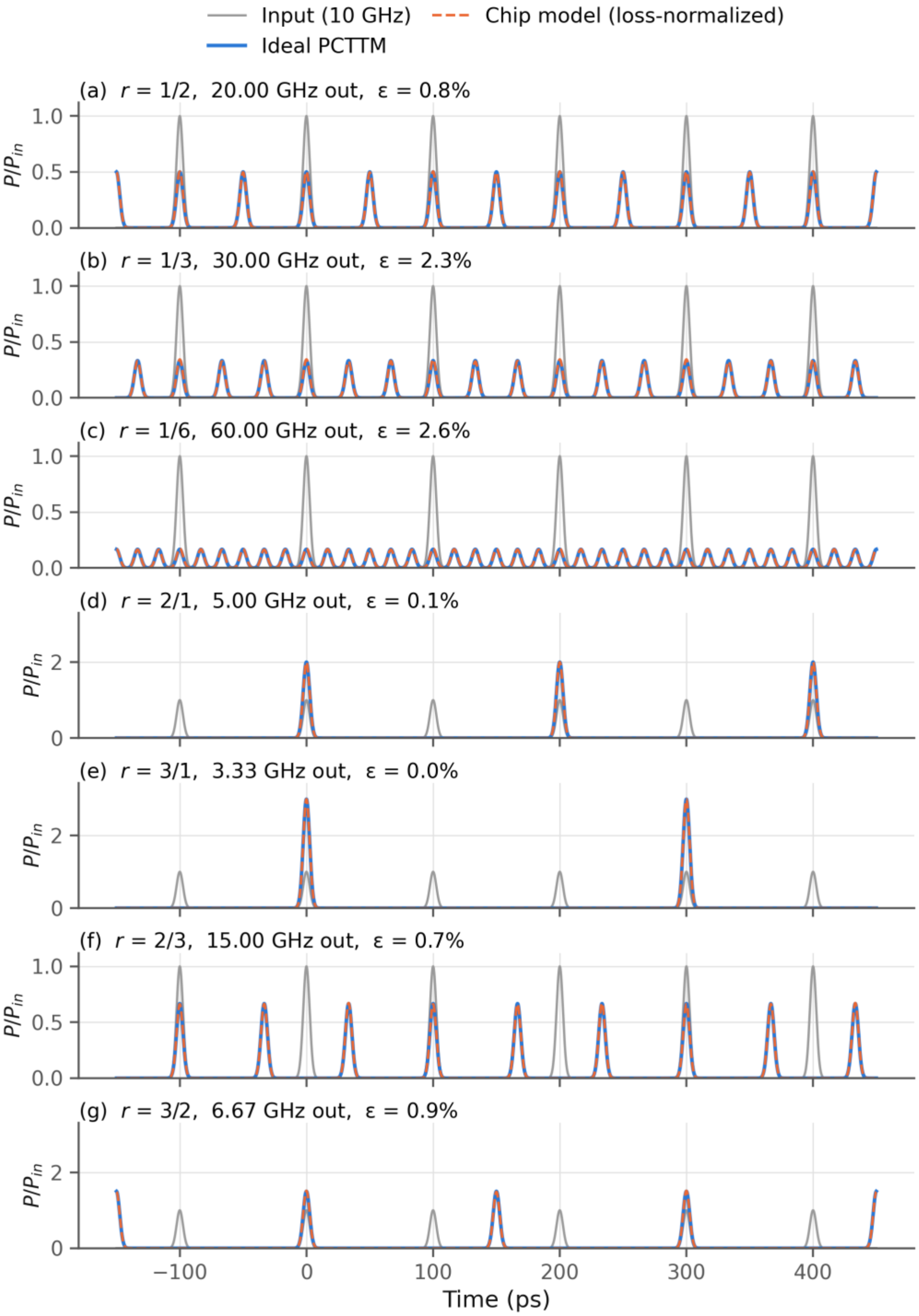

**Fig. 4.** Output intensity for all modes: input (grey), ideal PCTTM (blue) and circuit model (orange dashed, normalized by the insertion loss). Nominal scenario with 5 MHz rms lock error, 0.02 rad rms arm-phase error and $10^{-4}$ FSR spread; $\varepsilon$ is the intensity error of this instance.

**Table 4. Simulated performance of all modes**

| $r$ | Arms | $\varepsilon$ ideal lock (%) | $\varepsilon$ budget A (%) | IL (dB) | $\varepsilon$ budget A, foundry-$Q$ (%) | IL foundry-$Q$ (dB) | Spur. suppr. (dB) | Pulse var. (%) |
| --- | --- | --- | --- | --- | --- | --- | --- | --- |
| 1/2 | 6 | 1.1 | 1.8 / 3.3 | 5.4 | 2.3 / 4.0 | 7.6 | 36 / 25 | 3.8 / 10 |
| 1/3 | 6 | 0.8 | 2.3 / 3.9 | 5.4 | 2.8 / 3.8 | 7.7 | 37 / 29 | 5.2 / 11 |
| 1/6 | 6 | 1.5 | 3.6 / 5.4 | 5.4 | 4.2 / 5.9 | 7.7 | 30 / 23 | 9.8 / 19 |
| 2/3 | 12 | 0.3 | 1.6 / 2.8 | 5.7 | 1.8 / 2.4 | 8.2 | 42 / 35 | 1.7 / 4.4 |
| 3/2 | 18 | 0.2 | 1.4 / 2.7 | 5.6 | 1.3 / 2.3 | 8.1 | 38 / 31 | 2.7 / 5.6 |
| 2 | 12 | 0.1 | 0.2 / 0.2 | 5.7 | 0.6 / 0.6 | 8.2 | none | 0 |
| 3 | 18 | 0.01 | 0.1 / 0.1 | 5.6 | 0.1 / 0.1 | 8.1 | none | 0 |

Budget A: 5 MHz rms lock error, 0.02 rad rms arm-phase error and $10^{-4}$ rms FSR spread; $\varepsilon$ values are mean / 90th percentile over random instances. Nominal: 0.4 dB/cm, $\Gamma = 1.2$ GHz. Foundry-$Q$: intrinsic $Q$ of [21], $\Gamma = 1.8$ GHz. Insertion loss (IL) includes the modulator and excludes fiber coupling. Spurious-tone suppression (desired first harmonic over the strongest spurious RF tone below 100 GHz) and peak-to-peak pulse amplitude variation are given as mean / worst case for budget A. In division modes the output period equals the modulation period, so no spurious tones arise.

The rate-division modes ($r = 2, 3$) are almost insensitive to setting errors. Their output period equals the modulation period, so errors change the pulse shape only marginally and create no spurious tones. The rate-multiplication modes, in which $q_2$ sub-images must interfere with equal amplitudes, are the most demanding and set the calibration requirements. Even in the worst mode ($r = 1/6$), spurious tones remain at least 23 dB below the desired harmonic. With ideal locking, the residual error of the $q_1 = 1$ modes (0.8–1.5%) comes from weak coupling into the parked rings. Rings with tunable couplers could remove this contribution, at the cost of more control elements.

### *5.2 Line-by-line transfer function*

Figure 5 shows the calibrated transfer function at every comb line over ±180 GHz, i.e., six ring FSRs. The magnitude is flat within about ±0.05 dB. The phase error stays below 25 mrad and follows a smooth parabola, caused by the walk-off $\delta\nu \approx \pi\beta_2\Delta\nu^2/\beta_1$ of the ring resonances from the equally spaced comb and by the small dispersion of the paths. Consistently, the intensity error is unchanged for pulses from 6 ps down to 1.5 ps (bandwidths up to ±2 FSR replicas), and it rises to about 3.5% for 0.8 ps pulses. Section 5.7 analyzes shorter pulses.

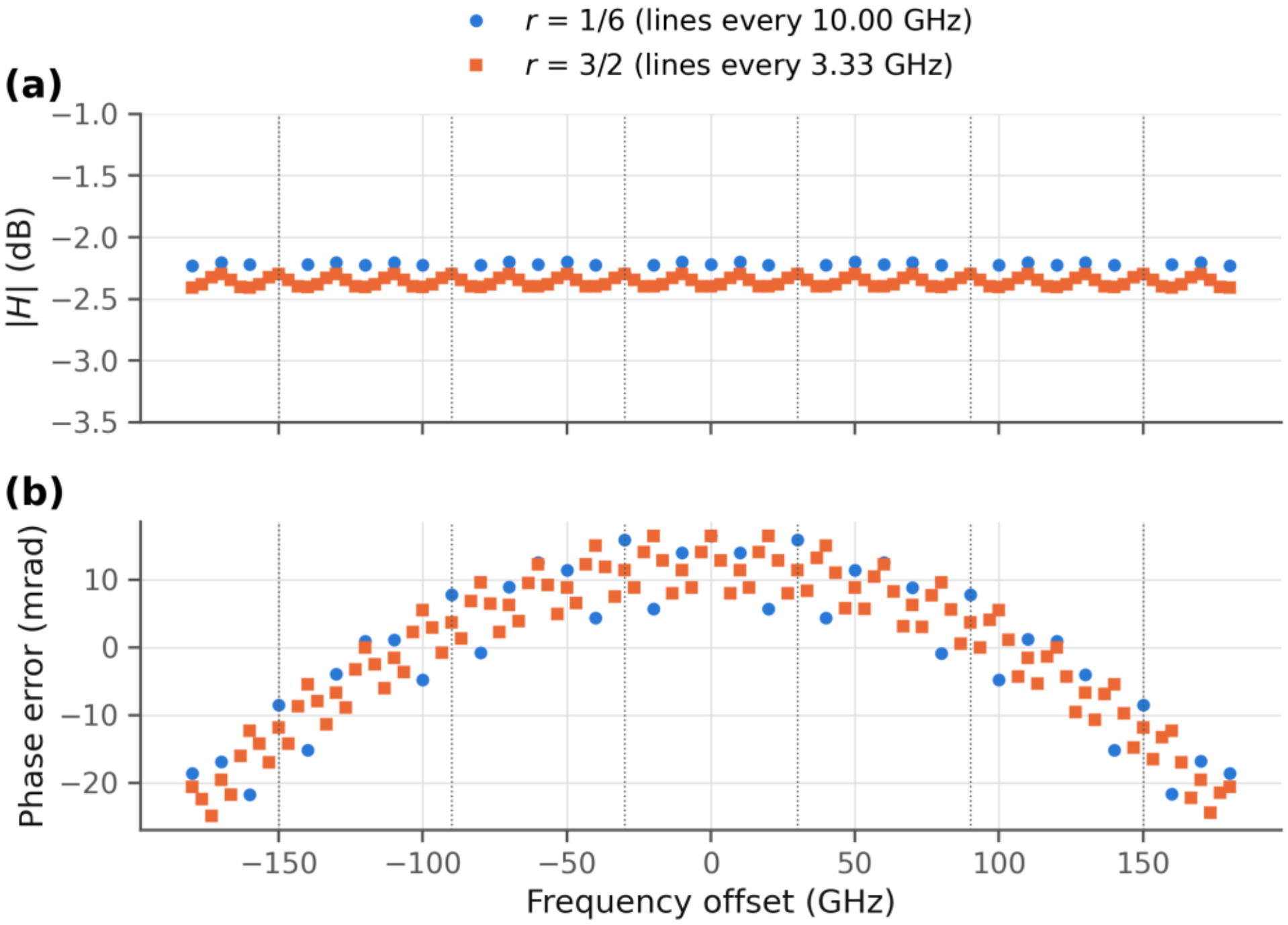

**Fig. 5.** Calibrated processor transfer at each comb line for $r = 1/6$ and $r = 3/2$ (nominal scenario, ideal lock). (a) Magnitude. (b) Phase error with respect to the target Talbot phase. Dotted lines mark ring FSR boundaries.

### *5.3 Ring linewidth and insertion loss*

The loaded linewidth $\Gamma$ sets the main trade-off (Fig. 6). Narrow rings approach the intrinsic linewidth $\Gamma_i$ and lose power at the drop port, whose efficiency is $(1 - \Gamma_i/\Gamma)^2$. Wide rings let upstream rings capture part of each line. In the nominal scenario the processor loss is minimum, 2.1–2.5 dB, for $\Gamma \approx$ 1.2–1.8 GHz. With the foundry-measured $Q$, the minimum rises to 4.2–4.8 dB at $\Gamma \approx$ 1.8–2.3 GHz. As a consistency check, the model predicts a drop loss of 2.4 dB per ring for the $Q$ values measured in [21], in agreement with the ≈2.5 dB reported there. Crosstalk between adjacent lines remains small even for $\Gamma$ close to the 3.33 GHz line spacing, because every leakage path traverses both a demultiplexing and a multiplexing ring, which squares the Lorentzian suppression.

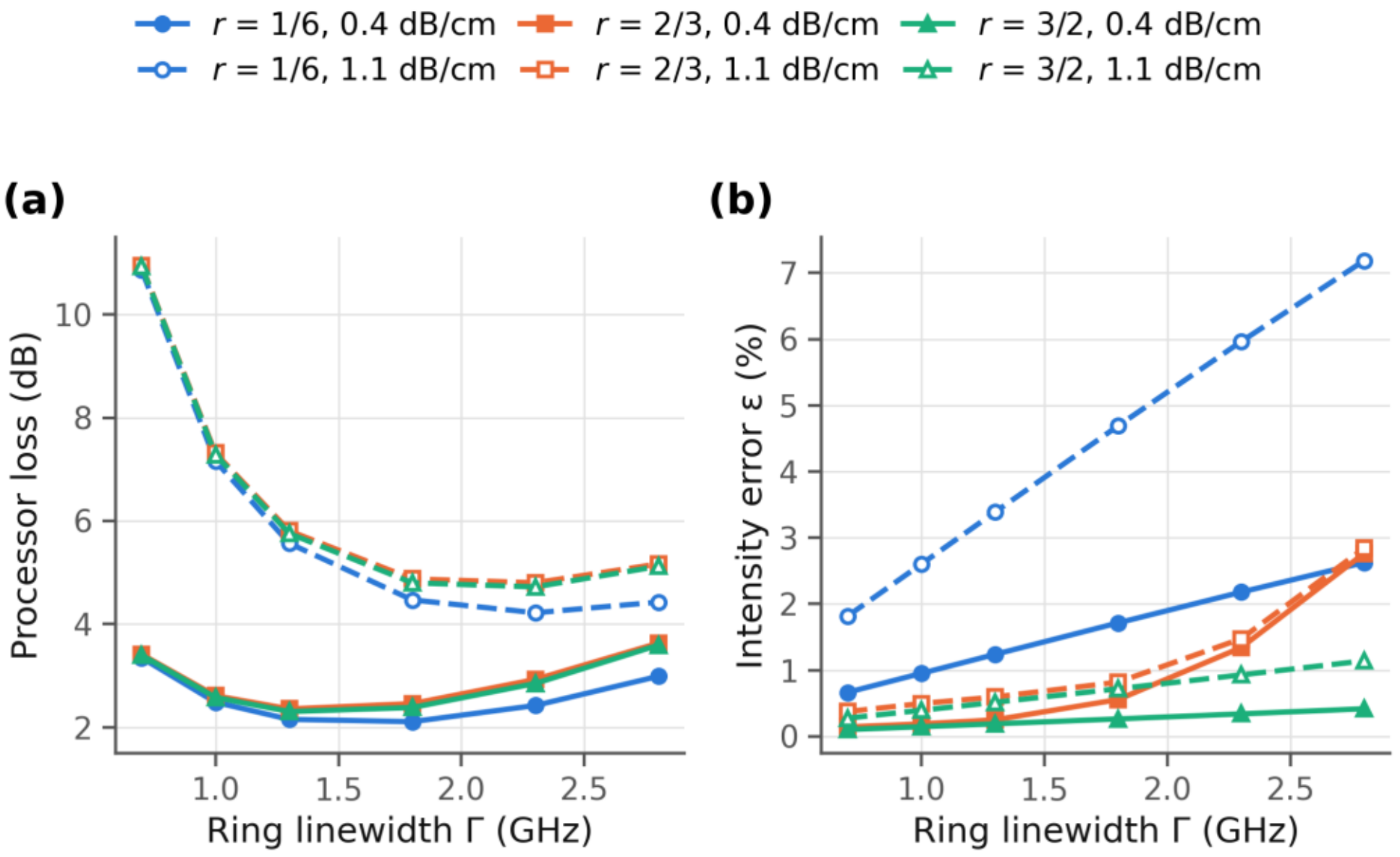

**Fig. 6.** (a) Insertion loss of the ring processor and (b) intensity error versus loaded ring linewidth, for the nominal (0.4 dB/cm, solid lines, filled markers) and foundry-$Q$ (1.1 dB/cm, dashed lines, open markers) scenarios, with ideal locking.

### *5.4 Tolerances and operating rules*

Figure 7 shows the sensitivity to the three dominant impairments, each varied separately. A differential detuning $\delta$ between rings produces a phase error of about $2 \cdot \mathrm{atan}(2\delta/\Gamma)$ per arm. For $r = 1/6$ and $\Gamma = 1.2$ GHz, 10 MHz rms yields about 3% error, and wider rings relax this requirement at a small cost in loss. The arm-phase error costs about 1.4% per 0.01 rad for $r = 1/6$ and about 0.5% per 0.01 rad for the fractional modes. A common error of the ring FSR with respect to $m \cdot \nu_r$ detunes the $j$-th FSR replica by $j$ times the error, and an uncorrected FSR error of 0.1% already produces 8% error at $r = 1/6$. Table 5 collects these and the remaining tolerances, which are analyzed in Appendices A–C.

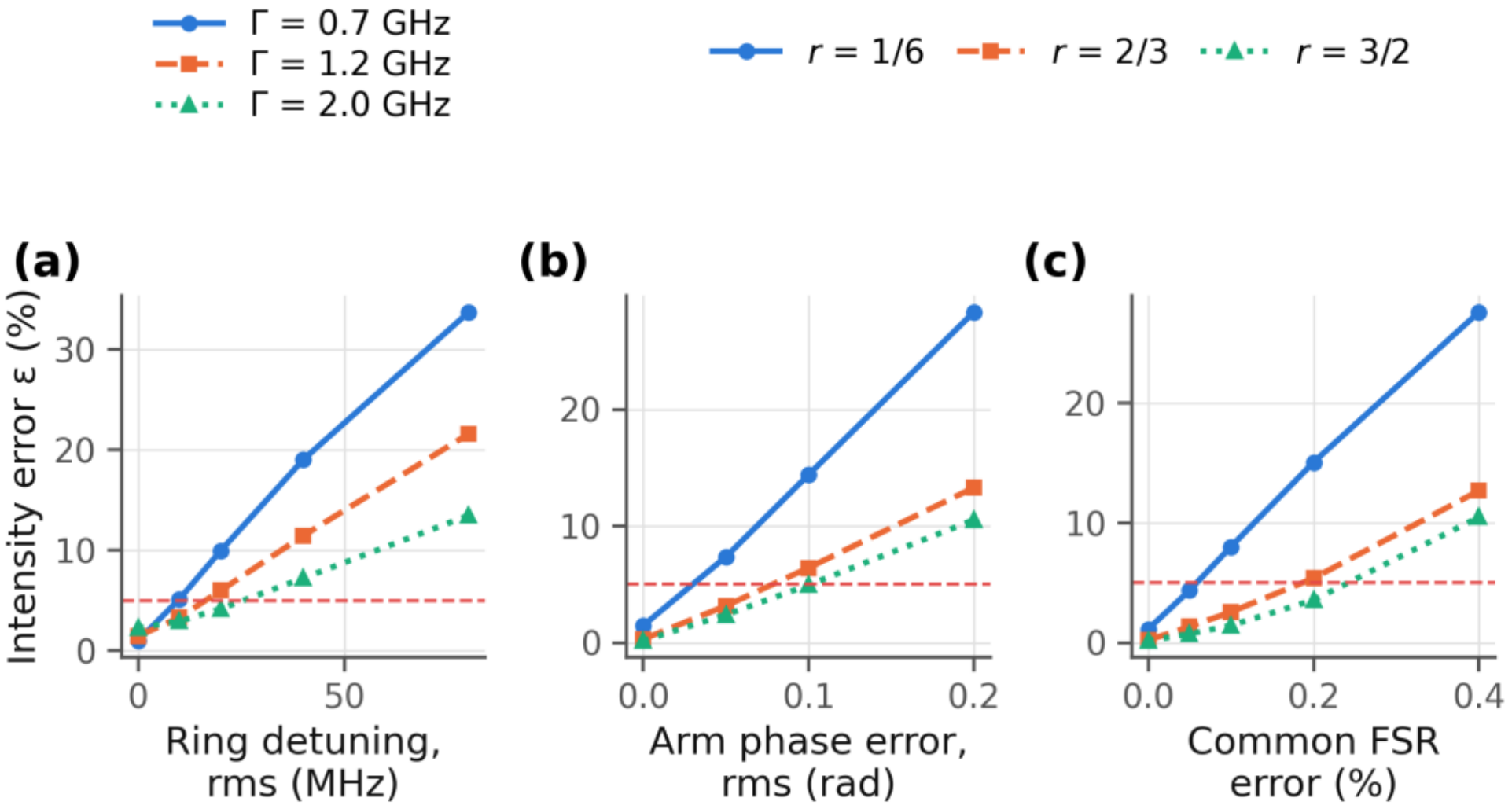

**Fig. 7.** Intensity error versus (a) rms differential ring detuning ($r = 1/6$, three linewidths), (b) rms arm-phase error and (c) common FSR error with respect to $6\nu_r$ ($\Gamma = 1.2$ GHz). Dashed line: 5%. Mean of six random instances in (a) and (b).

**Table 5. Tolerance specification for an intensity error below 5% in the worst mode**

| Parameter | Tolerance | How it is met |
| --- | --- | --- |
| Differential ring lock | $\leq 10$ MHz rms ($\Gamma = 1.2$ GHz); $\leq 20$ MHz ($\Gamma = 2$ GHz) | dither lock on tap photodiodes [25] |
| Arm phase | $\leq 0.03$ rad rms ($\leq 0.02$ rad for 90% yield) | closed-loop calibration on output tap |
| Common comb–chip drift | ±200 MHz (±20 mK) | chip temperature control or laser tracking |
| Common FSR error | $\leq 0.05\%$ if uncorrected | lock comb rate: $\nu_r$ = FSR/m |
| Ring-to-ring FSR spread | $\leq 3 \times 10^{-4}$ rms | wide, width-insensitive ring waveguides |
| Coupling $\kappa^2$ spread | $\leq 20\%$ rms ($\varepsilon \leq 4.1\%$) | standard lithography |
| Ring loss spread | $\leq 30\%$ rms ($\varepsilon \leq 4.0\%$) | standard lithography |
| Heater crosstalk | any (tested up to 5%) in closed loop; $< 0.2\%$ open loop | iterative closed-loop correction |
| Modulator bandwidth / skew / jitter | $\geq 6$ GHz / ±35 ps / $\geq 10$ ps rms | clock derived from comb synthesizer |
| Pulse width (walk-off) | $\geq 1.5$ ps | ring waveguide dispersion |
| Average input power | $\leq 6$–8 mW on chip (6 ps pulses) | two-photon absorption in the rings |

Four operating rules follow. First, the comb rate must be locked to the measured ring FSR, $\nu_r$ = FSR/m. For an electro-optic comb this only requires setting the RF synthesizer [23], and it removes the common FSR error, which fabrication cannot be expected to hold below 0.05%.

Second, each ring must be actively locked to its line, for instance by dithering on its tap photodiode, as is standard for silicon microrings [25]. A 5 MHz differential lock corresponds to about 0.5 mK of ring-to-ring temperature difference. Common drifts are tolerated up to about ±200 MHz, because they shift all arms equally.

Third, heater crosstalk must be corrected in closed loop. Without correction, a nearest-neighbour crosstalk of only 0.2% of the heater phase already produces 4–15% error, because ring heaters span up to $2\pi$ and a 1% leak detunes a ring by 600 MHz. Iterative closed-loop correction removes the effect completely in our simulations (Appendix A).

Fourth, the arm phases must be calibrated against a reference arm and then refined by maximizing the output RF harmonic at $q_2\nu_r/q_1$. With 0.5 mm arms, 0.02 rad corresponds to about 50 mK of arm-to-arm temperature difference. The modulator is undemanding: 6 GHz of electrical bandwidth suffices, drive-to-pulse skew is tolerated up to ±35 ps and transition jitter up to at least 10 ps rms, because the level transitions occur between pulses (Appendix C).

### *5.5 Noise, dynamics and power limits*

The ring bank transmits only narrow bands around the comb lines, so it also filters amplified spontaneous emission (ASE) between them. We added band-limited ASE to the input (signal-to-noise power ratio of 30 in a 300 GHz band) and compared the output pulse-peak signal-to-noise ratio (SNR) with that of a dispersion-based implementation of the same PCTTM (Appendix D). The dispersive implementation reproduces the Talbot noise averaging of rate-division modes, improving the SNR by 1.6 dB ($r = 2$) and 2.5 dB ($r = 3$), and degrades it by 1.4 dB for $r = 1/2$. The chip adds a further 2.2–3.5 dB in all modes, so that even ×2 rate multiplication improves the SNR by 2.1 dB instead of degrading it.

The processor settles within about 2 ns after the input is switched on (10–90% rise in about 1 ns), set by the 265 ps field decay time of the two cascaded rings (Appendix E). Reconfiguration is therefore limited by the thermal tuning (tens of µs), not by the optics. The ring enhancement (circulating-to-bus power ratio of 14.6) limits the average on-chip input power to about 6–8 mW. Above this, two-photon and free-carrier absorption, weighted by the pulsed circulating power, add more than 10% to the ring loss in the most loaded ring (six-arm modes, which concentrate one sixth of the power in each ring). The limit is set mainly by two-photon absorption, and it scales with the input peak-to-average power ratio (Section 5.7). Appendices D–G detail these analyses together with a power and control budget.

### *5.6 Comparison with a programmable mesh*

The same function can be emulated on a hexagonal programmable waveguide mesh [17,18]. Hexagonal cells of six basic unit lengths act as rings with FSR = $3\nu_r$ = 30 GHz, and tunable basic units (TBUs) act as couplers and routing. We modeled this implementation by setting the ring round-trip loss to six TBUs and adding about ten TBUs of routing loss, for assumed losses of 0.3 and 0.5 dB per TBU. Figure 8 compares the error–loss frontier for $r = 1/3$.

Each TBU adds loss inside the ring, so the intrinsic linewidth of a mesh ring is 2.0–3.3 GHz. The mesh therefore cannot provide rings that are both narrow enough to isolate 10 GHz lines and efficient enough to drop them. Along its trade-off frontier the mesh gives 13% error at 10 dB of loss and reaches about 5% only above 24 dB. The dedicated circuit reaches below 1% at 2.1–2.5 dB, and 2–4% at 4.2–6 dB with foundry-measured $Q$. The mesh remains well suited to proof-of-concept experiments with widely spaced combs (25–40 GHz), where its cells resolve the lines, and to multifunctional hardware. The dedicated bank is preferable for 10 GHz combs and for the complete PCTTM.

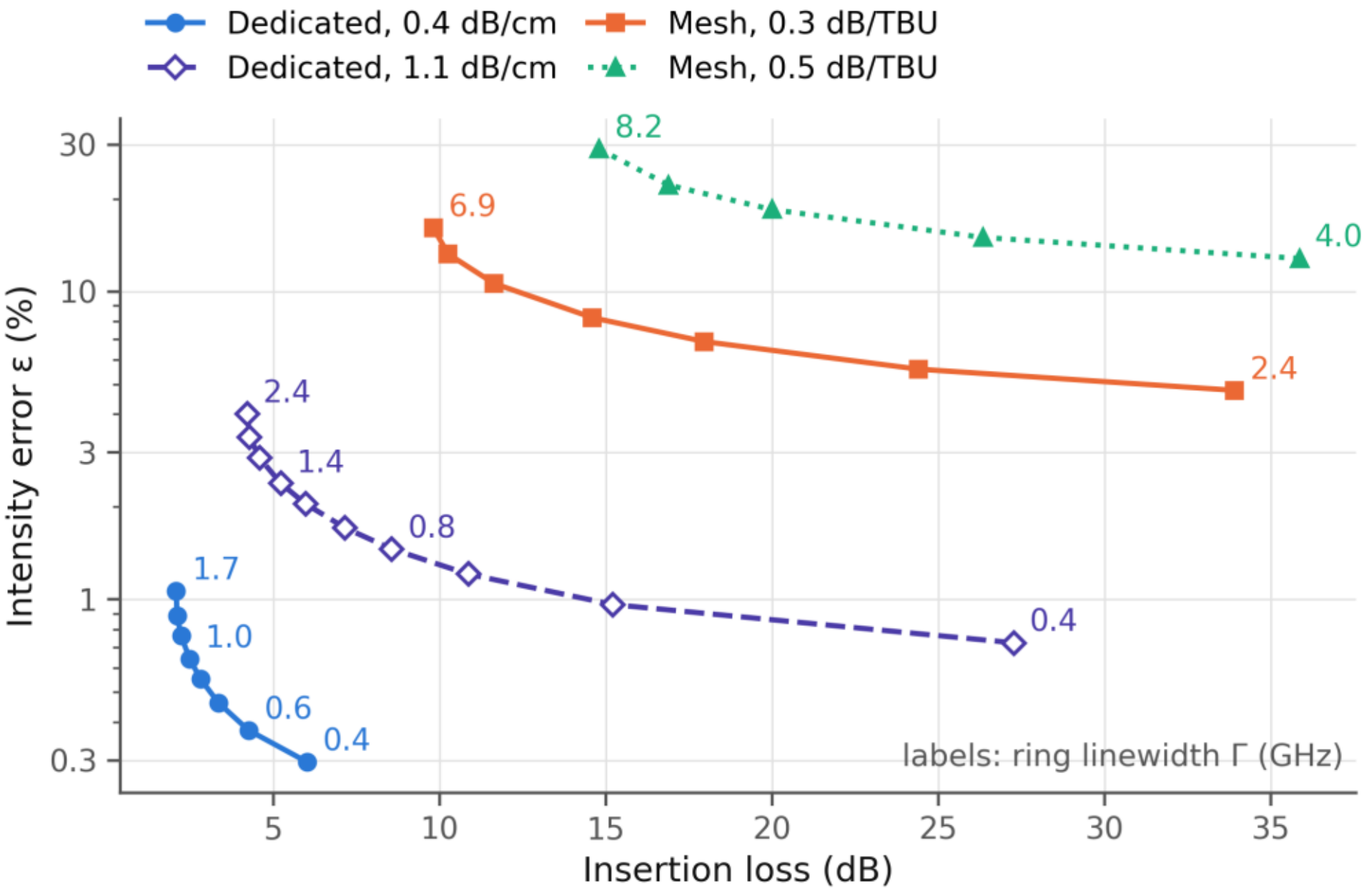

**Fig. 8.** Error–loss trade-off for $r = 1/3$: dedicated ring bank (nominal and foundry-$Q$ scenarios) and hexagonal-mesh emulation with 0.3 and 0.5 dB per tunable basic unit (TBU). Each point is one ring linewidth $\Gamma$ (labels, in GHz). Loss has a minimum versus $\Gamma$, so linewidths beyond that minimum are worse in both loss and error; these dominated points are omitted, leaving the non-dominated (Pareto) frontier.

### *5.7 Other comb sources: mode-locked lasers and soliton microcombs*

The design above assumes an electro-optic comb, whose repetition rate is set by an RF synthesizer and whose few tens of lines span about 0.1 THz. The processor itself is linear and acts line by line, so it accepts any periodic source $x(t) = \Sigma_k A_k \exp(i\psi_k)\exp[i2\pi(f_c + k\nu_s)t]$. Mode-locked lasers (MLLs) and dissipative Kerr soliton microcombs at 10 GHz differ from electro-optic combs in four respects: (i) their spectra are broader ($\mathrm{sech}^2$ pulses of 1–3 ps for MLLs and of 0.2–1 ps for microcombs); (ii) their repetition rate $\nu_s$ is set by the source cavity, not by a synthesizer; (iii) a microcomb carries a residual pump line well above the $\mathrm{sech}^2$ envelope, and an MLL may carry a residual chirp; and (iv) their peak-to-average power ratio is much higher. We modeled each of these features explicitly (Appendix I). The model also includes the fact that thermo-optic tuning shifts every resonance of a ring by an amount proportional to its optical frequency. A ring whose resonance is tuned by $\delta_a$ (a frequency shift, in Hz) therefore detunes the line at frequency offset $\Delta$ from the carrier by an extra $\delta_a\Delta/f_0$, where $f_0$ is the carrier frequency. The mean of $\delta_a$ over the bank is absorbed by the rate lock (or by the chip temperature, see below), so the residual is at most $(\mathrm{FSR}/2)\cdot\Delta/f_0$, i.e., 155 MHz at $\Delta = 1$ THz. This effect is negligible for the electro-optic comb: the budget-A errors of Table 4 change by less than 0.2 percentage points.

Figure 9(a) shows that optical bandwidth is the main limitation. Two walk-offs displace the ring resonances from the comb lines far from the carrier: the waveguide dispersion, $\delta f_D = \pi c\beta_2\Delta^2/n_g$ (73 MHz at $\Delta = 0.5$ THz and 294 MHz at 1 THz for the nominal $\beta_2 = 1.2$ $\mathrm{ps}^2/\mathrm{m}$ of Section 3), and the thermo-optic walk-off above. With the nominal waveguide, the mean error over four representative modes is 1.3% for 2 ps pulses, 3.5% for 1 ps and 16% for 0.5 ps. An off-chip compressor removes only the common quadratic part (dotted lines), so dispersion must be reduced in the ring waveguide itself. For $|\beta_2| \le 0.2$ $\mathrm{ps}^2/\mathrm{m}$ the error drops to 2.2% at 1 ps and 5% at 0.5 ps. The remaining error comes from the thermo-optic walk-off (Appendix I), which no waveguide design removes. It is reduced by broader rings ($\Gamma = 1.8$ GHz) or by band-limiting the source to about ±0.5 THz, i.e., to pulses of about 1 ps.

Figure 9(b) shows the tolerance to a mismatch between the source rate $\nu_s$ and FSR/m. Line $k$ is detuned by about $k\delta\nu_s$, where $\delta\nu_s = \nu_s - \mathrm{FSR/m}$, so the tolerance decreases as the bandwidth increases. The error rises by less than 1 percentage point up to about 3 MHz for 6 ps pulses and about 1 MHz for 0.5 ps pulses. An MLL or a microcomb whose rate cannot be tuned to this accuracy can be matched through the chip temperature instead: heating shifts all resonances by 9.3 GHz $K^{-1}$, which scales the FSR and moves FSR/m by −0.48 MHz $K^{-1}$. A ±10 K temperature range therefore covers ±5 MHz. The ring heaters then retune each resonance to its line, and the fabricated FSR need only be within about $5 \times 10^{-4}$ of $m \cdot \nu_s$.

Figure 9(c) shows the effect of the residual pump line of a microcomb. The excess pump power behaves as a continuous-wave background, which the Talbot processing does not map as it maps the pulses. It degrades the output even with an ideal processor (dotted lines): the error grows by about 0.6, 2 and 7 percentage points for a pump 3, 6 and 10 dB above the envelope. The chip adds nothing to this. The pump must therefore be suppressed to within about 3 dB of the envelope before the chip, for instance with a notch filter or by extracting the comb from the drop port of the microresonator.

Short pulses also lower the power limit, which is set by two-photon absorption in the modulator and the rings. For transform-limited 0.5 ps pulses (peak-to-average ratio 176), the modulator limits the average input to 2.7 mW and the rings to 0.9 mW. Because every element of the processor applies either a spectral phase or a temporal phase that is constant over each pulse, a chirp added before the chip commutes with the processing and can be removed after it. Figure 9(d) shows that a pre-stretch of up to 2 $ps^2$ (8 ps FWHM) leaves the error unchanged and raises the power limit to 7.5 mW, the same ring-limited value as for the electro-optic comb. Beyond about 4 $ps^2$ (16 ps FWHM), the stretched pulses overlap the modulator transitions and the rate-division modes degrade. The same argument shows that the residual chirp of an MLL is harmless if it is compensated after the chip. Short pulses slightly relax the modulator timing: the skew tolerance grows from ±35 ps to ±40 ps (Appendix I). The clock for the modulator can be recovered from a photodiode tap on the input.

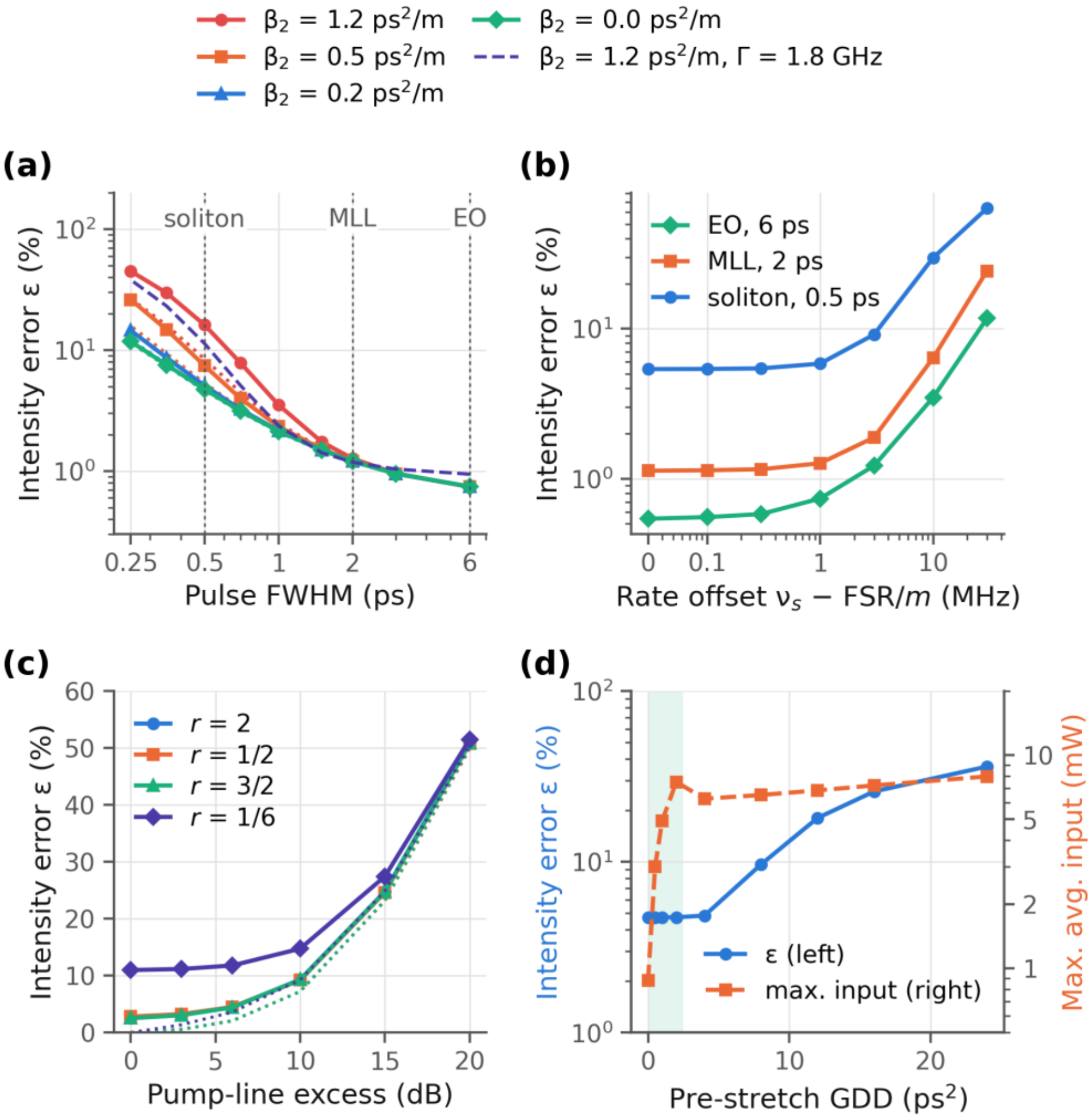

**Fig. 9.** Processing of non-electro-optic combs (ideal lock, thermo-optic walk-off included, $\beta_2 = 0$ in (b)–(d); mean over $r = 2$, 1/2, 3/2 and 1/6 unless stated). (a) Intensity error versus the FWHM of transform-limited $\text{sech}^2$ pulses, for several ring-waveguide dispersions $\beta_2$ (solid lines) and after an optimal off-chip compressor (dotted lines). (b) Error versus mismatch between the source rate and FSR/m (mean over $r = 3/2$, 1/6 and 2). (c) Error of 0.5 ps soliton pulses versus the excess power of the residual pump line, for the chip (solid) and for an ideal processor (dotted), with respect to the pump-free output. (d) Error (left axis) and maximum average input power (right axis) versus the GDD of a pre-stretcher placed before the chip and compensated after it, for 0.5 ps pulses. Stretched FWHM: 2.3, 4.1, 8.0, 16 and 31 ps for 0.5, 1, 2, 4 and 8 $\text{ps}^2$.

Table 6 compares the three source types under the fabrication and locking budget A of Table 4, together with their power limits. An MLL with 2 ps pulses performs like the electro-optic comb, with at most 4.5% error. A 0.5 ps soliton microcomb requires a dispersion-engineered ring waveguide and broader rings and still shows 7.7% error at $r = 1/6$. Band-limited to 1 ps, it performs within 5% in every mode. Narrow 220 nm silicon wires have anomalous dispersion ($\beta_2 \approx -0.7\ \text{ps}^2/\text{m}$ for a 450 nm width [24]), whereas wide strips have normal dispersion, so an intermediate width or a partial etch can bring $|\beta_2|$ below 0.2 $\text{ps}^2/\text{m}$. The resulting cross-section and its effect on loss and FSR spread must be verified with the process design kit.

**Table 6. Performance of the processor with different comb sources (10 GHz, budget A)**

| Source | Pulse (FWHM) | Chip variant | $\varepsilon$, all modes (%) | $\varepsilon$, $r \neq 1/6$ (%) | Max. avg. power: TL / pre-stretched (mW) |
|---|---|---|---|---|---|
| Electro-optic | 6 ps Gaussian | nominal | 0.1–3.7 | $\leq 2.5$ | 6.0–7.9 / – |
| MLL | 2 ps $\mathrm{sech}^2$ | nominal | 0.4–4.5 | $\leq 3.0$ | 2.9–3.4 / 5.6–7.2 |
| Soliton | 0.5 ps $\mathrm{sech}^2$ | nominal | 15.9–18.8 | $\leq 17.6$ | 0.9 / 7.5–10 |
| Soliton | 0.5 ps $\mathrm{sech}^2$ | $\lvert\beta_2\rvert \leq 0.2\ \mathrm{ps}^2/\mathrm{m}$ | 3.5–11.1 | $\leq 7.8$ | 0.9 / 7.5–10 |
| Soliton | 0.5 ps $\mathrm{sech}^2$ | $\lvert\beta_2\rvert \leq 0.2$, $\Gamma = 1.8$ GHz | 1.8–7.7 | $\leq 5.2$ | – |
| Soliton, band-limited | 1 ps $\mathrm{sech}^2$ | $\lvert\beta_2\rvert \leq 0.2\ \mathrm{ps}^2/\mathrm{m}$ | 0.9–6.3 | $\leq 4.0$ | 1.6–1.8 / 5.1–6.5 |
| Soliton, band-limited | 1 ps $\mathrm{sech}^2$ | $\lvert\beta_2\rvert \leq 0.2$, $\Gamma = 1.8$ GHz | 0.4–4.9 | $\leq 3.2$ | – |

$\varepsilon$: mean over four random instances of budget A (5 MHz rms lock error, 0.02 rad rms arm-phase error, $10^{-4}$ rms FSR spread), range over the seven modes of Table 2; the maximum is always $r = 1/6$. The model includes the thermo-optic walk-off, and the source rate is matched to FSR/m. Insertion loss is 5.4–5.8 dB in all cases. Power limits: two-photon and free-carrier absorption (10% of the linear ring loss, carrier lifetime 1–3 ns) and modulator two-photon absorption (0.2 dB), for $\Gamma = 1.2$ GHz; TL, transform-limited; pre-stretch of 4 $\mathrm{ps}^2$ (MLL) or 2 $\mathrm{ps}^2$ (soliton).

## 6. Discussion

Our initial assumption makes scaling explicit. Table 7 extends the design to the remaining factors of the fiber-based experiments of [8], choosing $\Gamma \approx 0.36\nu_r/q_{1,\mathrm{max}}$. The error stays below 0.15% in all cases, which confirms the rule. The cost is loss: narrower rings, needed to resolve the finer comb, bring the on-chip loss to 6.5–9.4 dB in the nominal scenario and 9.6–16.4 dB with foundry-measured $Q$. Supporting $q_2 = 4$ ($r = 7/4$) doubles $m$ and requires 84 arms. For large factor sets the practical limits are therefore ring loss and the number of heaters, photodiodes and lock loops. Low-loss silicon nitride rings would relax the first limit.

**Table 7. Scaling to the remaining factors of the fiber-based PCTTM experiments**

| $r$ | $m$ | Arms | Finest spacing (GHz) | $\Gamma$ (GHz) | $\varepsilon$ (%) | IL (dB) | IL foundry-$Q$ (dB) |
|---|---|---|---|---|---|---|---|
| 4/3 | 6 | 24 | 2.5 | 0.90 | 0.13 | 6.5 | 9.6 |
| 5/3, 5/2 | 6 | 30 | 2.0 | 0.72 | 0.11–0.12 | 7.1 | 11.0 |
| 7/2 | 6 | 42 | 1.43 | 0.51 | 0.08 | 8.6 | 14.5 |
| 8/3 | 6 | 48 | 1.25 | 0.45 | 0.10 | 9.4 | 16.4 |
| 7/4 | 12 | 84 | 1.43 | 0.51 | 0.06 | 9.0 | 15.7 |

Ideal lock; insertion loss (IL) includes the modulator. In the foundry-$Q$ scenario $\Gamma$ is increased by 50%.

The analysis of Section 5.7 shows that the architecture is not tied to electro-optic combs. For broadband sources, the usable optical bandwidth is set by the ring-waveguide dispersion and by the frequency dependence of thermo-optic tuning, both of which scale inversely with the ring linewidth. A linear passive filter cannot create new comb lines, so rate division requires the on-chip modulator. The modulator can be bypassed for pure multiplication. The on-chip loss reduces the absolute Talbot peak gain $r$. When net passive amplification is the goal, integrated or external optical amplification is needed, and the noise advantage of Section 5.5 then applies to the amplified signal. The main uncertainties of the design are the waveguide parameters ($n_g$, $\beta_2$, propagation loss) and the modulator figures of merit, which were taken as representative values for a generic 220 nm SOI process [22]. The comb-rate locking rule absorbs deviations of the FSR, and the foundry-$Q$ scenario shows that the design remains functional with measured ring losses. An experimental validation is the natural next step. A reduced version with a widely spaced comb can be tested on existing programmable processors [17,26] before a dedicated 18-arm chip is fabricated.

## 7. Conclusion

We have proved that, for lossless repetition-period multiplication by a factor $q_1/q_2$, the combined spectral phase of the phase-controlled temporal Talbot method is periodic in the comb-line index with period exactly $q_1q_2$. A parallel microring bank with FSR $m \cdot \nu_r$ and $m \cdot q_1$ arms therefore implements it on combs of arbitrary bandwidth for every $q_2$ dividing $m$. For a 10 GHz comb, an 18-arm silicon circuit with an on-chip phase modulator provides seven reprogrammable period-multiplication factors between 1/6 and 3 without dispersive media, replacing up to 220 km of fiber.

Circuit-level simulations including fabrication spread, locking, heater crosstalk, modulator timing, noise and nonlinear limits predict the following. Mean intensity errors are at most 4.2%, and spurious RF tones are at least 23 dB below the signal. On-chip losses are 5.4–8.2 dB depending on the ring $Q$. The output SNR is up to 3.5 dB higher than that of a dispersive implementation. These figures hold provided the comb rate is locked to the ring FSR and heater crosstalk is corrected in closed loop. Mode-locked lasers with 2 ps pulses perform like electro-optic combs. Soliton microcombs require a dispersion-engineered ring waveguide, a band limit of about ±0.5 THz, suppression of the pump line and rate matching through the chip temperature. The approach is compatible with demonstrated silicon microring filter-bank technology.

## Appendix A. Thermal crosstalk between heaters

Each heater induces a thermal phase in its own element and a fraction of it in neighbouring elements. We model nearest-neighbour coupling $x$ and second-neighbour coupling $x/4$ within each of the three heater chains: demultiplexing rings, arms and multiplexing rings. Heater phases are positive and lie in $[0, 2\pi)$. In open-loop operation the calibrated settings are applied without correction, so every element receives the crosstalk of its neighbours. In closed-loop operation the settings are updated iteratively until the actual phases reach their targets modulo $2\pi$. This mimics a lock loop that measures the actual state through the tap photodiodes and the output. Figure 10 shows that open-loop operation is extremely sensitive: 0.2% crosstalk yields 4–15% error, because a ring heater spans up to $2\pi$ and a 1% leak of $2\pi$ detunes a neighbour by 600 MHz. Closed-loop correction converges in fewer than 60 iterations for crosstalk up to 5% and restores the nominal performance.

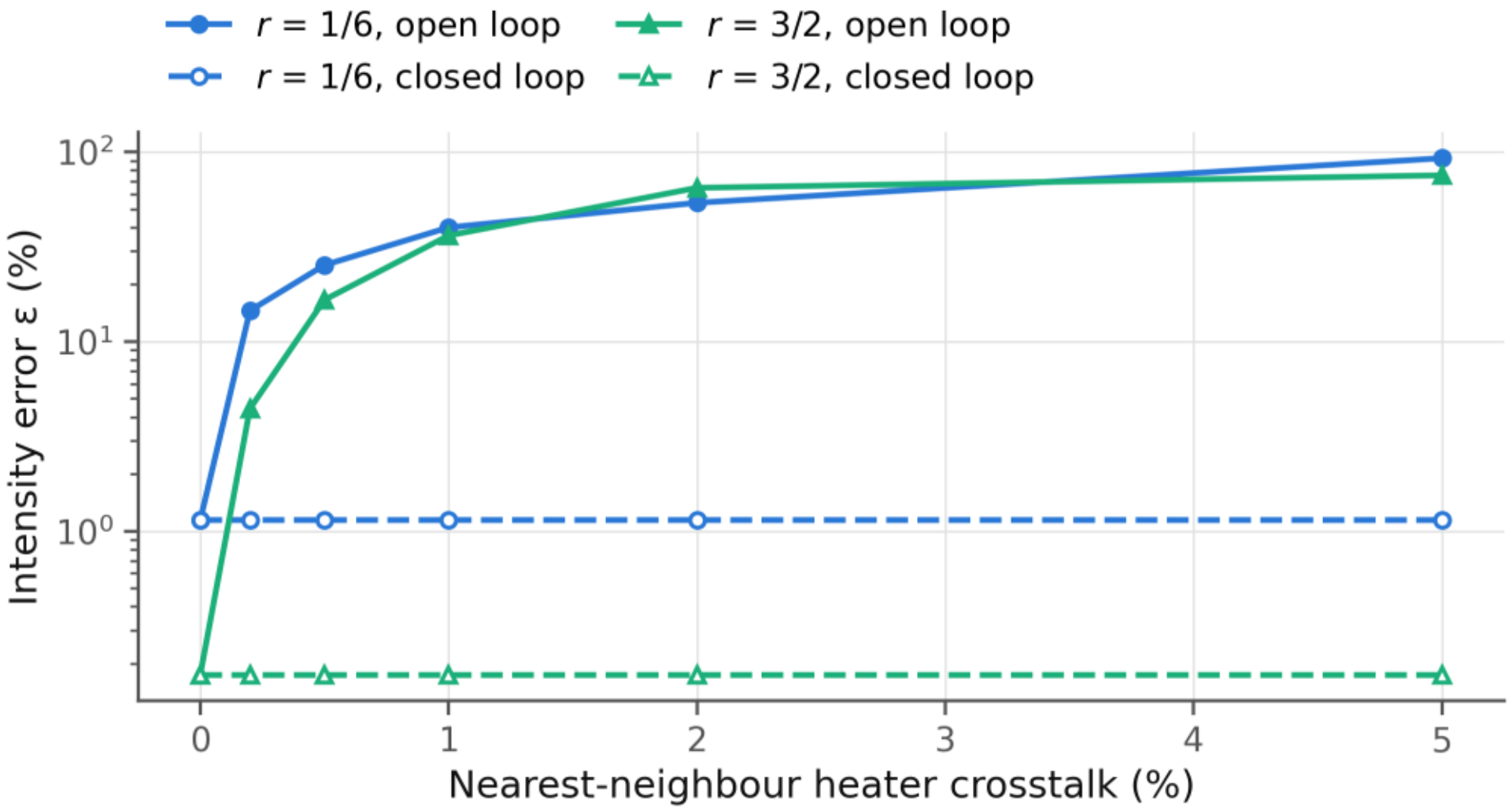

**Fig. 10.** Intensity error versus nearest-neighbour heater crosstalk, without correction (open loop, filled markers) and with iterative closed-loop correction (open markers).

## Appendix B. Fabrication spread of coupling and loss

The calibration corrects phases but not amplitudes, so ring-to-ring spreads of the coupling coefficient and of the propagation loss produce amplitude imbalance between arms. They also shift the phase response of each ring away from its center. Figure 11 shows the error for independent Gaussian spreads applied to all 36 rings (six instances per point). A 10% rms spread of $\kappa^2$ raises the worst-mode error from 1.1% to 2.2%, and a 20% rms spread of the loss to 2.8%. The fractional modes are nearly insensitive. Standard lithography therefore suffices.

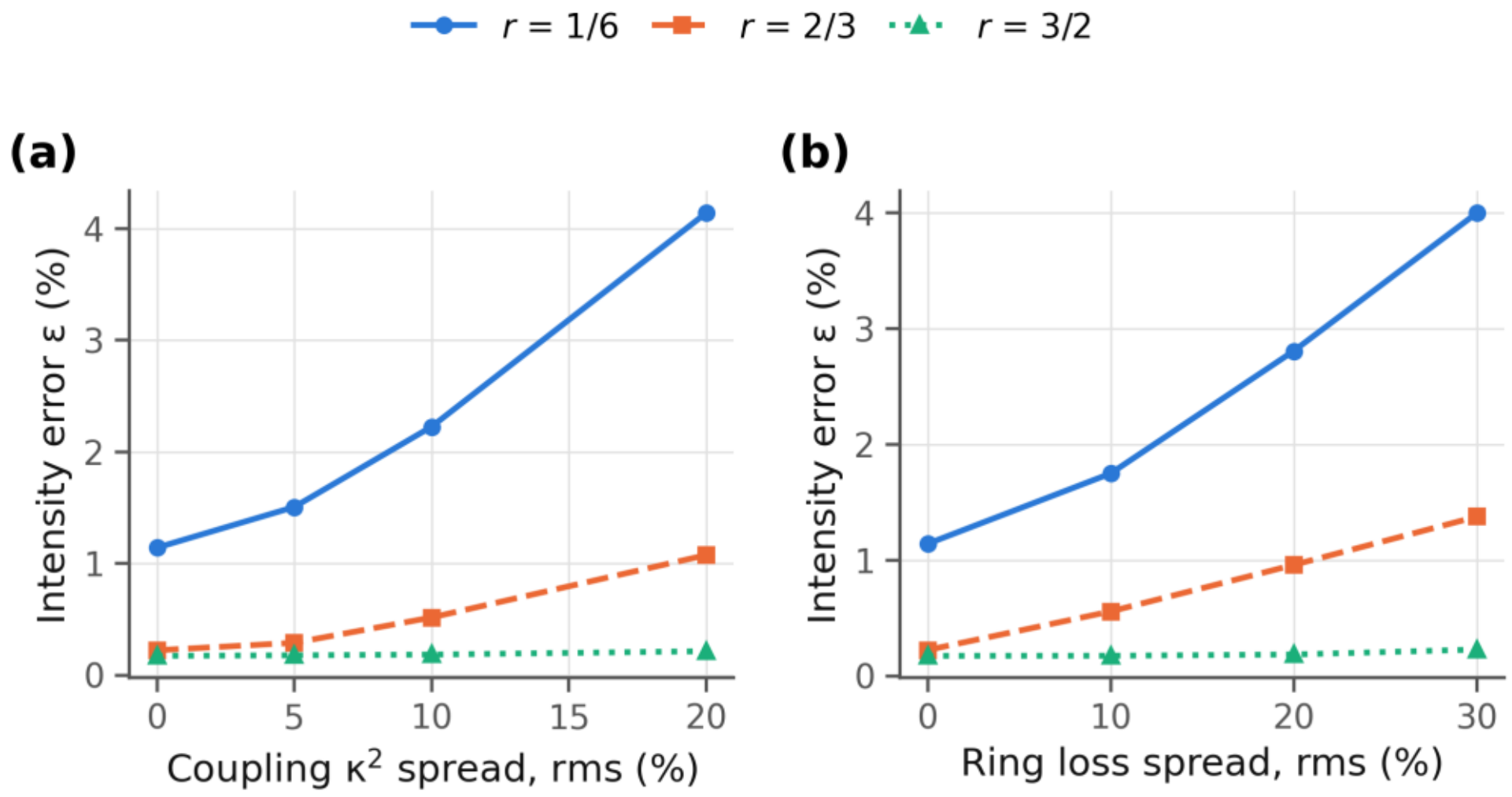

**Fig. 11.** Intensity error versus rms spread of (a) the ring power coupling $\kappa^2$ and (b) the ring propagation loss.

## Appendix C. Modulator timing

The modulator must change level between pulses. We shifted all transitions by a common skew and added random Gaussian jitter to each transition (30 GHz drive bandwidth). Because transitions nominally occur 50 ps from the 6 ps pulses, skews up to ±35 ps have no effect. The error rises steeply only when the transition edge reaches the pulse (Fig. 12). Jitter up to 10 ps rms has no measurable effect. A clock derived from the same synthesizer that drives the comb is therefore sufficient.

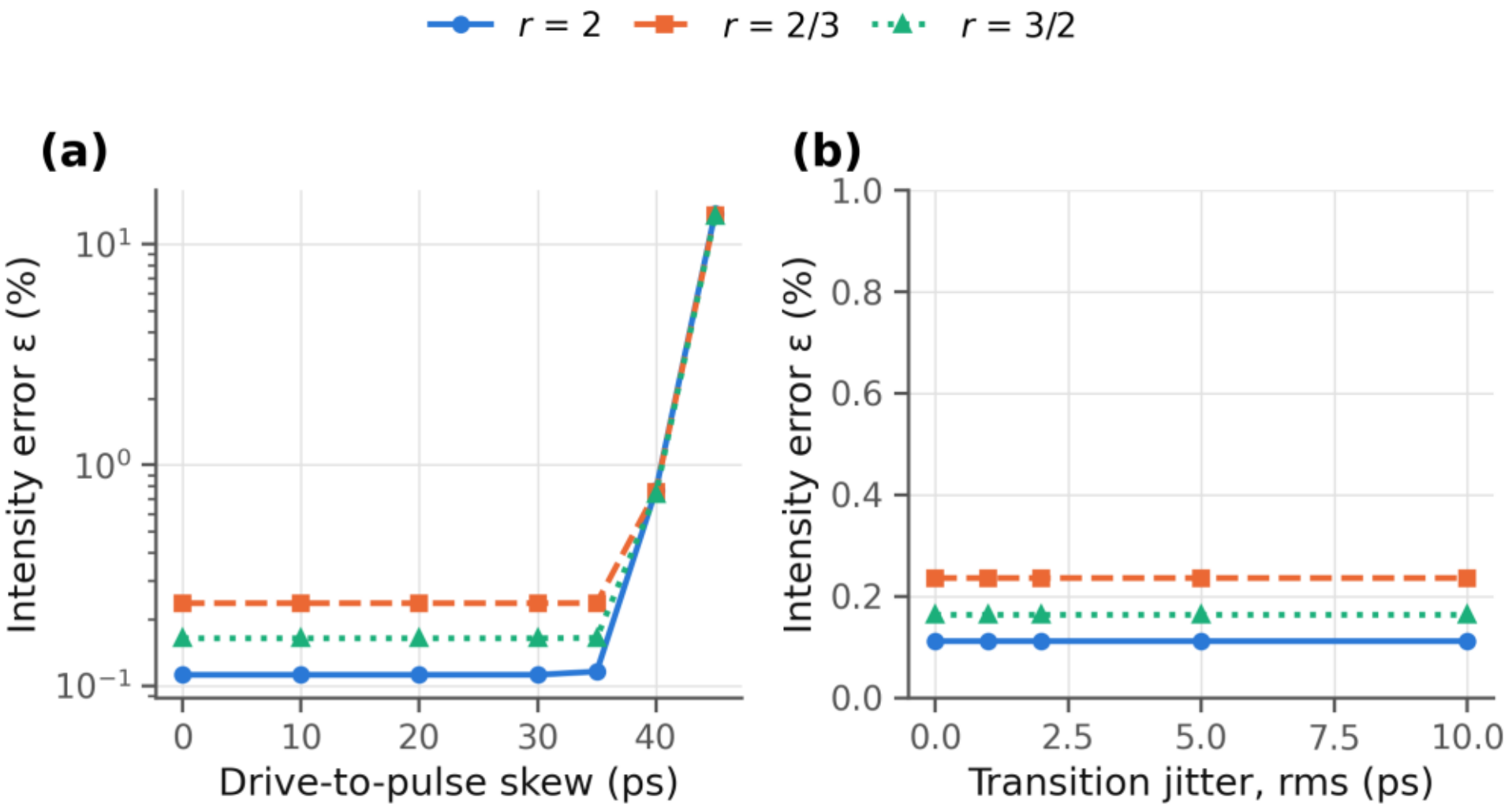

**Fig. 12.** Intensity error versus (a) drive-to-pulse skew and (b) rms jitter of the level transitions.

## Appendix D. Noise

We added complex Gaussian noise, band-limited to ±150 GHz, to the input field at a signal-to-noise power ratio of 30 (and 100) and propagated it through (i) a dispersion-based PCTTM, emulated by the continuous parabolic phase that coincides with $\Phi_k$ at the comb lines, and (ii) the ring-bank chip. The same ideal modulator was used in both cases. The pulse-peak SNR, defined as mean over standard deviation of the peak intensity, was evaluated over 12 noise realizations of 120 periods. Table 8 and Fig. 13 summarize the results. The dispersive implementation reproduces the known Talbot noise averaging of rate-division modes. The ring bank additionally rejects noise between the comb lines. Its advantage over the dispersive implementation is 2.2–3.5 dB and is nearly independent of the noise level.

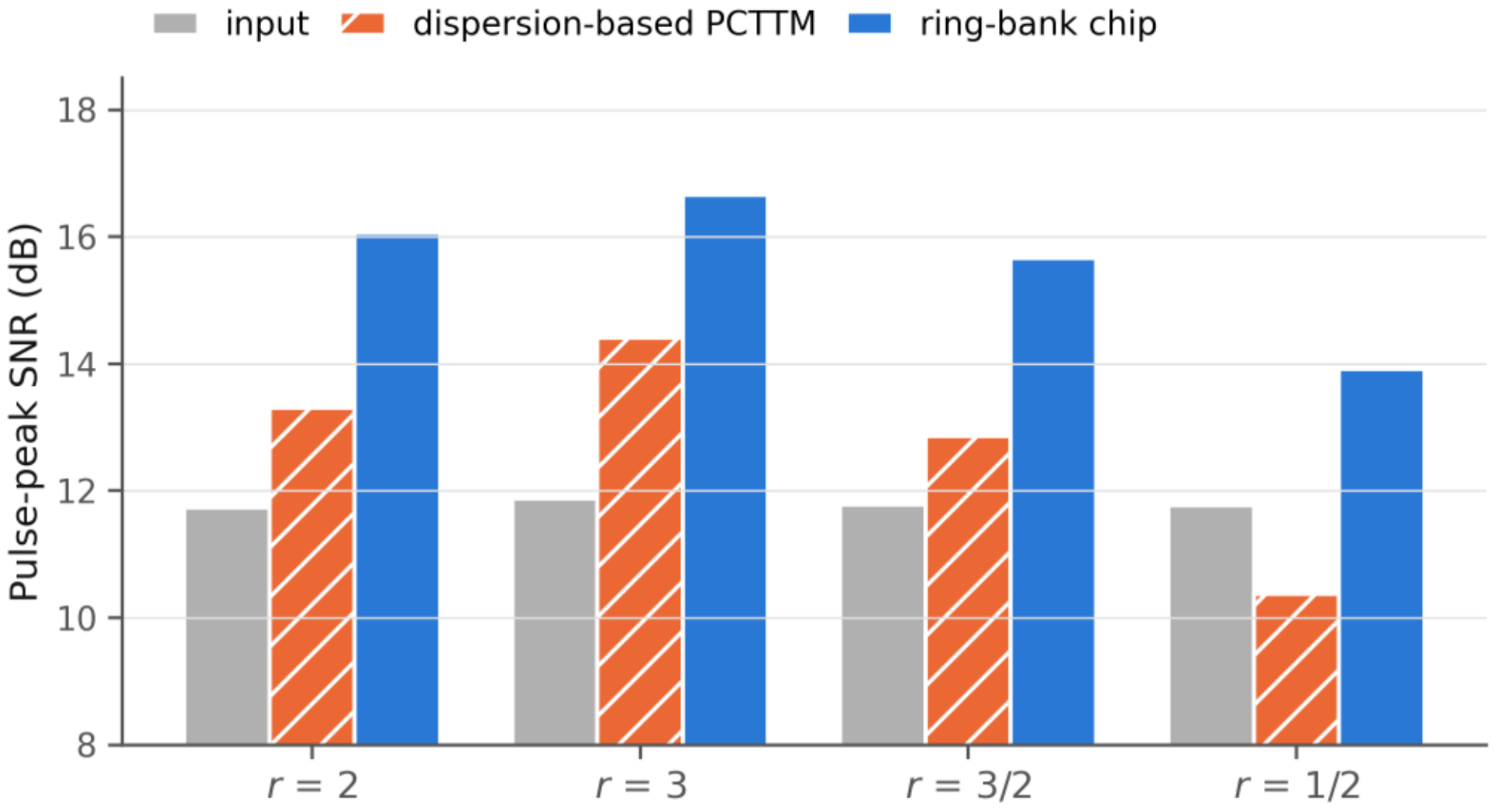

**Fig. 13.** Pulse-peak SNR at the input, after a dispersion-based PCTTM and after the ring-bank chip, for a signal-to-noise power ratio of 30 in a 300 GHz band.

**Table 8. Pulse-peak SNR (dB) for two input noise levels**

| $r$ | Input (S/N = 30) | Dispersive | Chip | Input (S/N = 100) | Dispersive | Chip |
| --- | --- | --- | --- | --- | --- | --- |
| 2 | 11.7 | 13.3 | 16.1 | 14.4 | 15.8 | 18.4 |
| 3 | 11.9 | 14.4 | 16.7 | 14.4 | 17.2 | 19.7 |
| 3/2 | 11.8 | 12.9 | 15.7 | 14.4 | 15.4 | 18.5 |
| 1/2 | 11.8 | 10.4 | 13.9 | 14.4 | 12.9 | 16.4 |

## Appendix E. Dynamics

Using an input gated on for 6 ns within a 12 ns periodic window, we computed the output pulse peaks relative to their steady-state values (Fig. 14). The response is set by the cascade of the demultiplexing and multiplexing rings, each with a field decay time $1/(\pi\Gamma) = 265$ ps (photon lifetime 133 ps). The output rises from 10% to 90% in about 0.9 ns, reaches 90% about 1.4 ns after switch-on, and settles within 1% after about 2 ns, independently of the mode. Reconfiguring the modulator pattern therefore takes effect within a few nanoseconds, whereas retuning rings or arm phases is limited by the thermal time constant (tens of µs).

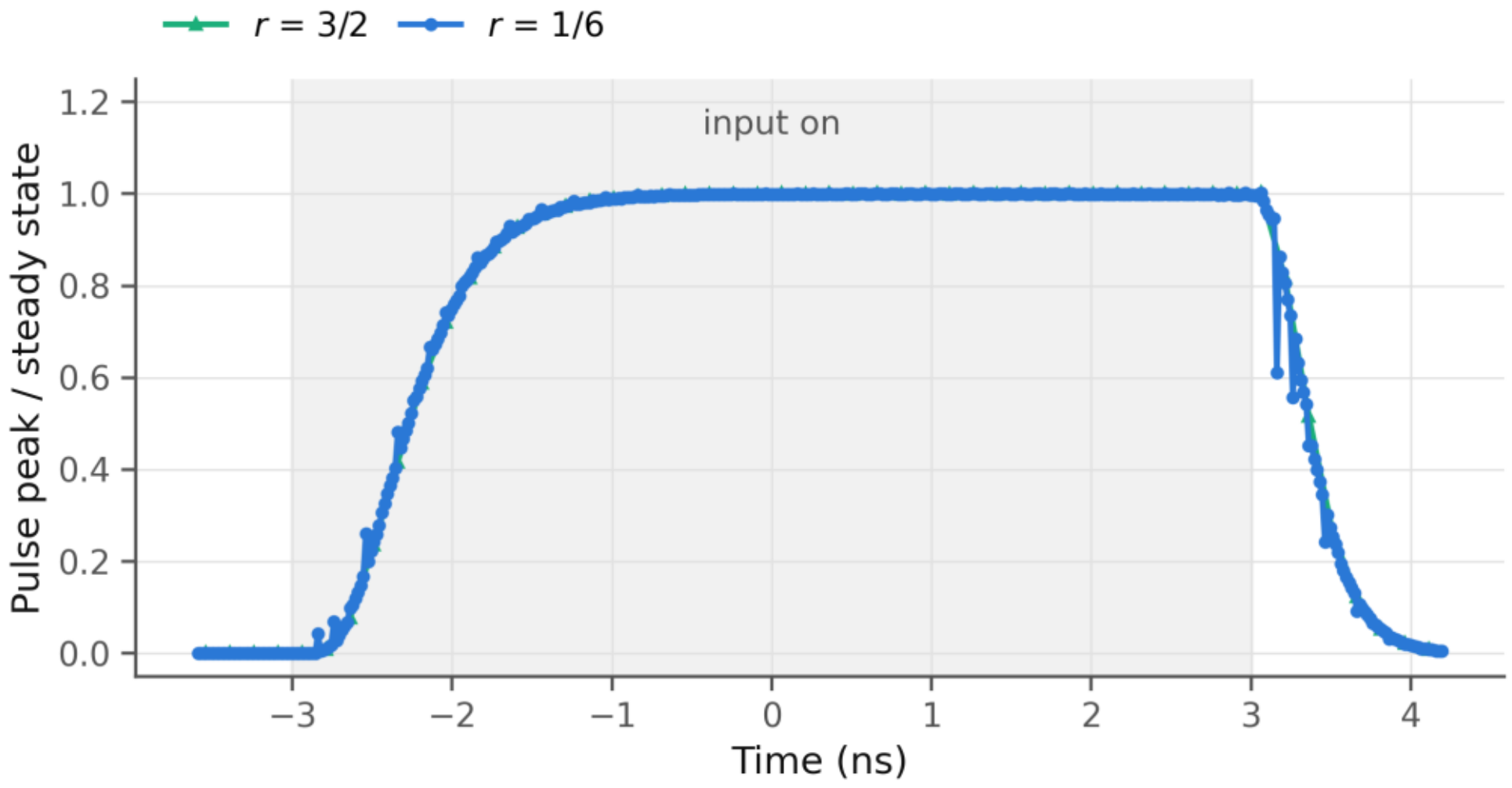

**Fig. 14.** Output pulse peaks, normalized to steady state, when the input is switched on at $t = -3$ ns and off at $t = +3$ ns.

## Appendix F. Nonlinear power limits

At resonance, the circulating power in an add-drop ring exceeds the bus power of the resonant line by $B = \kappa^2/(1 - t^2\rho)^2 = 14.6$. The most loaded rings are those of the six-arm modes ($q_1 = 1$), each of which collects one sixth of the lines. For $r = 1/2$ the worst ring carries a mean circulating power of 2.45 $P_{\text{in}}$ and a peak power of 6.3 $P_{\text{in}}$, where $P_{\text{in}}$ is the average input power. Two-photon absorption ($\beta_{\text{TPA}} = 0.7$ cm/GW) acts on the instantaneous power, so the loss seen by the signal is weighted by the power: $\alpha_{\text{TPA}} = \beta_{\text{TPA}}\langle P^2\rangle/(\langle P\rangle A_{\text{eff}})$. The free-carrier density follows the time average of the generation rate, $N = \beta_{\text{TPA}}\tau\langle P^2\rangle/(2\hbar\omega A_{\text{eff}}^2)$, and adds the loss $\sigma_{\text{FCA}}N$ ($\sigma_{\text{FCA}} = 1.45 \times 10^{-21}$ $m^2$, carrier lifetime $\tau$ = 1–3 ns, $A_{\text{eff}} = 0.35$ $\mu m^2$). Keeping this extra loss below 10% of the linear ring loss, which corresponds to about 0.08 dB of additional drop loss per ring, requires $P_{\text{in}} \leq 7.9$ mW for $\tau = 1$ ns, or $\leq 6.0$ mW for $\tau = 3$ ns. Two-photon absorption dominates (about three quarters of the extra loss at $\tau = 1$ ns), so sweeping out the carriers with a reverse-biased junction would raise the limit only slightly. At these powers the Kerr index change ($\approx 2.5 \times 10^{-7}$) shifts the resonances by about 13 MHz. The shift is static for a periodic input and is followed by the lock loops. In the single-mode bus and modulator ($A_{\text{eff}} = 0.2$ $\mu m^2$), the power-weighted two-photon absorption over the 4 mm modulator stays below 0.2 dB up to 29 mW average input for the 6 ps pulses (peak-to-average ratio 15.7). Appendix I gives the limits for shorter pulses.

## Appendix G. Power and control budget

**Table 9. Estimated electrical power and control resources**

| Element | Count | Assumption | Power |
| --- | --- | --- | --- |
| Ring heaters | 36 | mean phase $\pi$; $P_\pi$ = 20 mW (no trench) / 3 mW (trench) | 0.72 W / 0.11 W |
| Arm heaters | 18 | mean phase $\pi$; same heater efficiency | 0.36 W / 0.05 W |
| Modulator (on chip) | 1 | 3.3 $V_{pp}$ into 50 Ω termination | ≈ 0.05 W |
| Photodiodes | 19 | tap monitors | negligible |
| Total on chip | | | ≈ 1.1 W / 0.2 W |

The heater efficiencies are assumptions representative of titanium nitride heaters without and with thermal isolation trenches. Driver electronics are excluded. Control requires 54 heater DAC channels (9 bits resolve 0.02 rad over $2\pi$), 19 photodiode ADC channels, and one multilevel RF channel at 10 GBd.

## Appendix H. Scaling details

Table 7 was obtained with the sparse evaluation of Section 4, on simulation windows of $2q_1q_2$ (or $6q_1q_2$) periods. The ring linewidth was set to 0.36 times the finest line spacing in the nominal scenario and 1.5 times that in the foundry-$Q$ scenario. No attempt was made to optimize the linewidth per factor, so the losses in Table 7 are conservative.

## Appendix I. Comb sources other than electro-optic combs

**Source model.** A source is a periodic field whose comb $x(t) = \Sigma_k A_k \exp(i\psi_k)\exp[i2\pi(f_c + k\nu_s)t]$ is defined by its repetition rate $\nu_s$, its envelope $A_k$, its spectral phase $\psi_k$ and its line offset $f_c$. We use three presets. The electro-optic comb is a train of transform-limited 6 ps Gaussian pulses, as in Sections 3–5. The mode-locked laser (MLL) is a train of 2 ps $\text{sech}^2$ pulses, with optional residual group-delay dispersion (GDD) and third-order dispersion. The soliton microcomb is a train of $\text{sech}^2$ pulses of 0.25–1 ps, with an optional excess power of the central (pump) line over the $\text{sech}^2$ envelope. Random line-power ripple can also be added. Since $f_c$ is followed by the ring locks, it plays no role. The rate $\nu_s$ may differ from the value FSR/m for which the rings were designed. In that case the rings are locked to the actual lines in the central FSR and the modulator clock follows $\nu_s$. The simulation window is 12 periods with an integer number of samples per period and a sampling step no longer than one twelfth of the pulse width, so that the comb remains exactly periodic.

**Thermo-optic walk-off.** A change $\Delta n$ of the effective index shifts a resonance at frequency $f$ by $-f\Delta n/n_g$, i.e., in proportion to $f$. A heater that tunes a ring by $\delta_a$ at the carrier $f_0$ therefore also changes its FSR by $-\delta_a \text{FSR}/f_0$. We model this with a heater phase that scales as $(1 + \Delta/f_0)$ in both rings and arms. The mean of $\delta_a$ over the bank is absorbed by the rate lock or the chip temperature, and only ring-to-ring differences remain (at most FSR/2 = 30 GHz). The resulting walk-off, $\delta_a\Delta/f_0$, reaches 155 MHz at $\Delta$ = 1 THz. Figure 15(a) shows that it has no effect on the electro-optic comb but dominates the error for pulses shorter than about 1 ps once the waveguide dispersion has been removed. Broader rings reduce it.

**FSR spread, timing and power.** For 0.5 ps pulses, a ring-to-ring FSR spread of $10^{-4}$ rms is still tolerated, whereas $3\times10^{-4}$ increases the error by a factor of about 2.6 [Fig. 15(b)]. Because the pulses occupy a smaller fraction of the slot, the drive-to-pulse skew tolerance grows from ±35 ps to ±40 ps [Fig. 15(c)]. Table 10 lists the power limits obtained with the method of Appendix F for several pulse widths and pre-stretch values. For transform-limited pulses the limits scale inversely with the pulse width. A pre-stretch of a few $\text{ps}^2$ restores the ring-limited value of 6–8 mW, and further stretching brings no benefit because the power circulating in each ring becomes almost continuous.

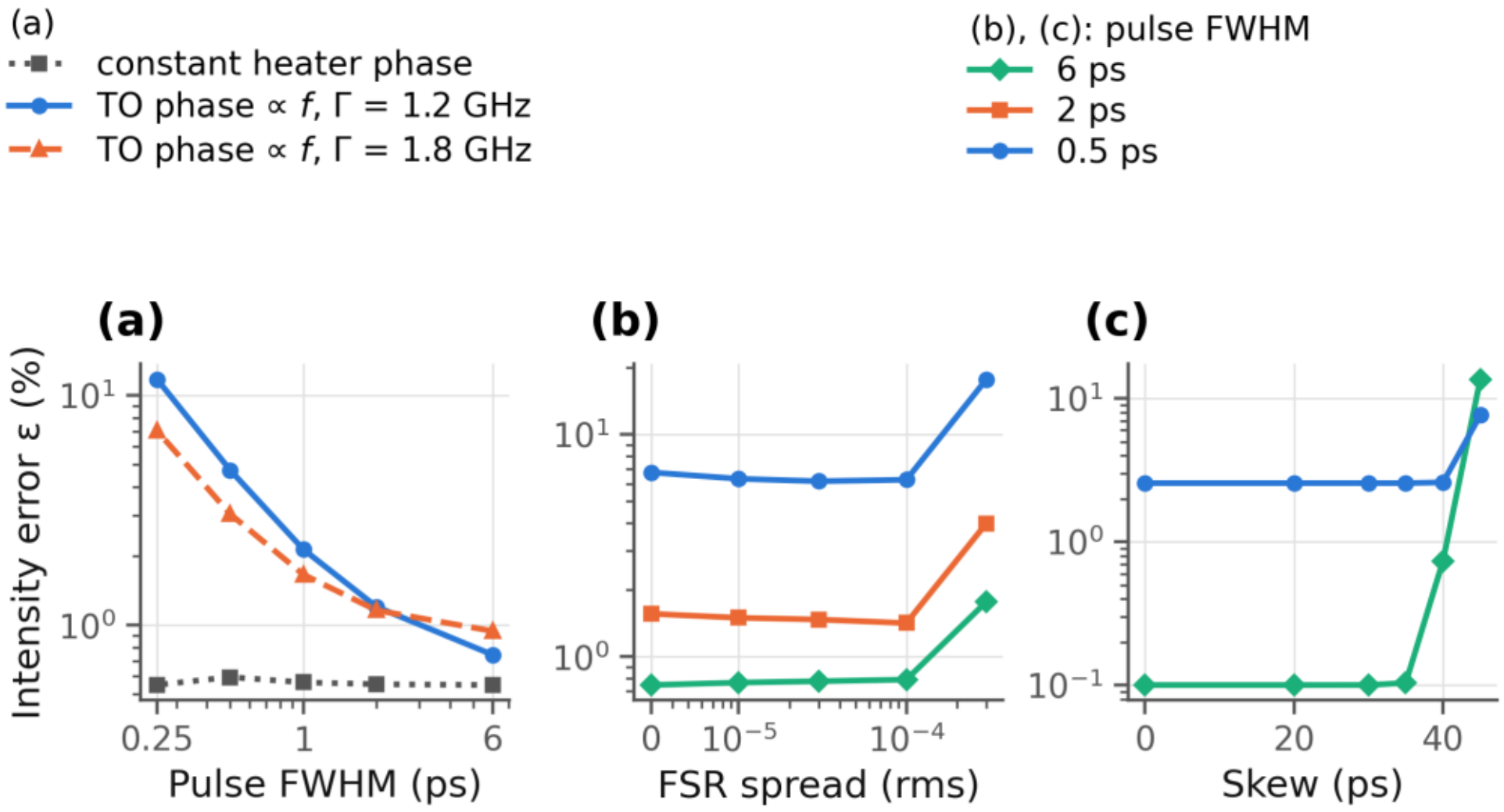

**Fig. 15.** (a) Intensity error versus pulse width with a frequency-independent heater phase (dotted) and with the thermo-optic phase proportional to optical frequency, for $\Gamma = 1.2$ and 1.8 GHz ($\beta_2 = 0$, ideal lock; mean over $r = 2, 1/2, 3/2, 1/6$). (b) Error versus ring-to-ring FSR spread for three pulse widths (mean over $r = 3/2$ and 1/6 and four instances). (c) Error versus drive-to-pulse skew of the modulator for 6 ps and 0.5 ps pulses (mean over $r = 2$ and 3/2).

**Table 10. Nonlinear limits on the average input power for different pulses**

| Pulse | Peak/average | Modulator (mW) | Rings, $\tau = 1$ ns (mW) | Rings, $\tau = 3$ ns (mW) |
| --- | --- | --- | --- | --- |
| 6 ps Gaussian (EO) | 15.7 | 29 | 7.9 | 6.0 |
| 2 ps $sech^2$ (MLL) | 44 | 11 | 3.4 | 2.9 |
| 2 ps $sech^2$ + 4 $ps^2$ | 17 | 26 | 7.2 | 5.6 |
| 1 ps $sech^2$ | 88 | 5.5 | 1.8 | 1.6 |
| 1 ps $sech^2$ + 2 $ps^2$ | 20 | 23 | 6.5 | 5.1 |
| 0.5 ps $sech^2$ (soliton) | 176 | 2.7 | 0.93 | 0.88 |
| 0.5 ps $sech^2$ + 2 $ps^2$ | 11 | 44 | 10.1 | 7.5 |
| 0.25 ps $sech^2$ | 353 | 1.4 | 0.48 | 0.46 |

Modulator: power-weighted two-photon absorption ≤ 0.2 dB over 4 mm ($A_{eff} = 0.2$ $µm^2$). Rings: two-photon plus free-carrier absorption ≤ 10% of the linear loss in the most loaded ring over all seven modes ($\Gamma = 1.2$ GHz). A pre-stretch given in $ps^2$ is applied before the chip and compensated after it.

**Funding.** Generalitat Valenciana under program Endavant.

**Disclosures.** The authors declare no conflicts of interest.

**Data availability.** Data underlying the results presented in this paper are available upon request from the authors